\documentclass{article}
\usepackage{amsmath}
\usepackage{amsthm}
\usepackage{amsfonts}
\usepackage{amssymb}
\usepackage{mathtools}
\usepackage[margin=3cm]{geometry}
\usepackage{dirtytalk}
\usepackage{tikz}
\usepackage{subcaption}
\usetikzlibrary{patterns}
\usepackage{url} 
\usepackage{empheq}
\usepackage{hyperref}
\usepackage{cleveref}
\usepackage{dsfont}
\usepackage{comment}
\usepackage{color}

\newtheorem{theorem}{Theorem}
\newtheorem{lemma}[theorem]{Lemma}
\newtheorem{proposition}[theorem]{Proposition}
\newtheorem{corollary}[theorem]{Corollary}

\theoremstyle{definition}
\newtheorem{definition}[theorem]{Definition}
\newtheorem{example}[theorem]{Example}
\newtheorem{observation}[theorem]{Observation}
\newtheorem{remark}[theorem]{Remark}
\newcommand{\N}{\mathds{N}}

\newcommand{\F}{\mathds{F}}

\newcommand{\R}{\mathds{R}}

\newcommand{\rank}{\textnormal{rk}}

\newcommand{\PG}{\textnormal{PG}}

\newcommand{\dH}{\textnormal{d}}
\newcommand{\wH}{\textnormal{w}}
\newcommand{\supp}{\textnormal{supp}}

\newcommand{\Ccal}{\mathcal{C}}

\newcommand{\Scal}{\mathcal{S}}
\newcommand{\Bcal}{\mathcal{B}}
\newcommand{\Rcal}{\mathcal{R}}

\newcommand{\Gcal}{\mathcal{G}}

\newcommand{\Tcal}{\mathcal{T}}

\newcommand{\Gbf}{\mathbf{G}}
\newcommand{\Hbf}{\mathbf{H}}
\newcommand{\gbf}{\mathbf{g}}
\newcommand{\cbf}{\mathbf{c}}
\newcommand{\mbf}{\mathbf{m}}

\newcommand{\Bbf}{\mathbf{B}}

\newcommand{\bbf}{\mathbf{b}}

\newcommand{\ebf}{\mathbf{e}}
\newcommand{\Sbf}{\mathbf{S}}

\newcommand{\xbf}{\mathbf{x}}
\newcommand{\vbf}{\mathbf{v}}
\newcommand{\pbf}{\mathbf{p}}
\newcommand{\ybf}{\mathbf{y}}
\newcommand{\ubf}{\mathbf{u}}
\newcommand{\sbf}{\mathbf{s}}

\title{Improving Maximum Service Rates in Coded Distributed Storage Through Non-Systematic Recovery}

\usepackage{authblk}

\author[1]{Andrea Di Giusto\thanks{A.D.G. is supported by the European Commission through MSCA-DN project ENCODE.}}
\author[1]{Alberto Ravagnani\thanks{A.R. is supported by the Dutch Research Council NWO through grant VI.Vidi.203.045 and by the European Commission via the ENCODE MSCA-DN project.}}
\author[2]{Emina Soljanin\thanks{E.S. was supported in part by the National Science Foundation (NSF) under Grant CCF-2122400.}}
\affil[1]{Eindhoven University of Technology, the Netherlands} 
\affil[2]{Rutgers University, New Jersey, U.S.A.}

\date{}

\begin{document}

\maketitle

\renewcommand{\thefootnote}{\fnsymbol{footnote}}
\footnotetext{
Views and opinions expressed are those of the authors only and do not necessarily reflect those of the European Union or the European Research Council Executive Agency. Neither the European Union nor the granting authority can be held responsible for them. 

Some of the results in this paper have been presented at ISIT 2026.

\textit{Corresponding author:}
\href{mailto:a.di.giusto@tue.nl}{a.di.giusto@tue.nl}.
}
\renewcommand{\thefootnote}{\arabic{footnote}}

\begin{abstract}
    \noindent We introduce a framework for studying the Service Rate Region of different generator matrices of the same linear code.
    We relate the structure of recovery sets of an arbitrary matrix to coset properties of the dual code. Under this approach,
    choosing a generator matrix with good recovery properties becomes a covering problem for the dual code.
    We apply this insight to
    optimize the maximum achievable rate for each data object.
    We develop bounds and other mathematical tools to study arbitrary generator matrices, showing that certain carefully chosen non-systematic matrices 
    perform better than any systematic matrix generating the same code.
    This arguably counterintuitive result follows directly from the code-theoretic study of this problem.
    We then examine different families of codes, constructing examples where this performance improvement is achieved, such as oval codes and codes supporting $q$-ary designs.
    Finally, we establish a new link between the Service Rate Region and list decoding, using worst-case list-decoding configurations to improve the recovery of a single data object in MDS-coded systems.
\end{abstract}

\medskip

\section{Introduction}

Distributed Storage Systems (DSS) have become ubiquitous in contemporary technologies such as cloud services and data centers.
In a DSS, data is stored redundantly on separate servers and accessed by many concurrent users.
The design and analysis of redundancy strategies capable of handling high volumes of requests have become important due to the potential efficiency gains.
Although replication of data objects according to their popularity is a reliable solution~\cite{patterson1988case}, it is also expensive in terms of storage resources.
Erasure coding has gained attention as an alternative solution that guarantees high performance while keeping storage costs in check: see, for example, \cite{dimakis2011survey,gribaudo2016improving,shen2025survey} and references therein.
Essentially, a matrix $\Gbf$ defines a redundancy strategy for a DSS.
In this context, the Service Rate Region (SRR) has recently emerged as a measure of the access properties of coded distributed storage redundancy policies~\cite{aktacs2017service,aktacs2021service}.

Mathematically, the SRR $\Lambda(\Gbf)$ is a polytope whose internal points are the cumulative vectors of requests the system can serve.
See~\cite{alfarano2024service} for a study of the polytopal properties of the SRR.
Although a recently established research area, the SRR connects to many pre-existing topics.
Known connections include codes for Private Information Retrieval (PIR) and batch codes~\cite{alfarano2023service,kazemi2020combinatorial}, as well as Majority Logic Decoding (MLD) algorithms~\cite{fazeli2015codes,ly2025maximal,ly2026optimum}.

Much of the existing literature on the SRR focuses on describing the region of matrices $\Gbf$ that generate certain linear codes.
In these works, a specific generator matrix $\Gbf$ of a code is chosen and the corresponding code's properties are then leveraged to describe the region $\Lambda(\Gbf)$.
For example, many works use systematic matrices, corresponding to redundancy strategies storing at least one identical copy of each data object.
Systematic matrices are considered for example in~\cite{aktacs2021service,kazemi2020combinatorial,alfarano2024service,ly2025maximal}, where the regions of Simplex, Hamming and MDS codes are studied.
Two prominent examples of non-systematic matrices appear in~\cite{ly2026serviceRM} and~\cite{ly2026serviceMDS}.
In~\cite{ly2026serviceRM} the authors consider Reed-Muller codes and the generator matrix obtained by evaluating multivariate monomials of bounded degree, which is standard in the literature.
In~\cite{ly2026serviceMDS}, however, the authors consider non-systematic matrices that generate MDS codes.

All of these works have the common denominator of prescribing the generator matrix $\Gbf$ of a given code $\Ccal$.
In this paper, instead, we fix a code $\Ccal$ and search for generator matrices $\Gbf$ with optimal properties.
In particular, we focus on maximizing the recovery rate for each data object, that is, the maximum volume of requests for every single object that the system can support.
We introduce the concept of recovery basis, which allows us to better compare redundancy strategies by shifting the focus away from the matrix $\Gbf$.
We frame the problem of analyzing a code's possible access structures in purely coding-theoretic terms (that is, independently of the choice of the generator matrix~$\Gbf$), generalizing the SRR framework.
In this setting, we prove a generalization of the dual distance bound~\cite{alfarano2024service}, showing that non-systematic matrices inherently offer the potential for higher maximum achievable rates.
We develop some tools that are later used to study non-systematic recovery properties of certain codes.
In particular, we show two families of examples of \textit{balanced} non-systematic systems (see~\Cref{def:balanced_SRR}) that outperform their systematic counterparts.
The first is given by oval codes, special MDS codes related to ovals in projective planes whose study we initiated in~\cite{di2026oval}.
Using the projective geometry of ovals, we find non-systematic matrices whose regions have a simple and elegant description.
The second family of examples consists of codes supporting $q$-ary $t$-designs.
We note that while previous work focused on codes supporting combinatorial designs~\cite{ly2025maximal}, our paper is the first to consider the $q$-ary generalization (first introduced in~\cite{delsarte1973four}).
It will be clear that this is not merely an exercise in style, as $q$-ary designs are needed to treat non-systematic matrices of $q$-ary codes.
We characterize the maximum achievable rates of balanced recovery systems arising from codes that support $q$-ary designs.
This is a powerful general result, allowing us to describe the maximum achievable rates of matrices that seemed intractable even with computer assistance.
In all of these cases, the maximum achievable rates are achieved by fully non-systematic matrices.
These matrices also allow us to describe some previously unknown properties of some codes: for example, we find that the extended ternary Golay code is a 4-PIR code.
We also discuss majority decoding algorithms whenever possible: they have small error-correction capability but extremely low complexity.

The paper is organized as follows.
The brief preliminaries on coding theory are in~\Cref{sec:preliminaries}; in~\Cref{sec:standard_SRR} we present the standard formulation of the SRR problem.
In~\Cref{sec:general_SRR}, we generalize the SRR framework by introducing recovery bases, which help to frame the problem in coding-theoretic terms. 
In particular,~\Cref{lem:dual_code_cosets} and~\Cref{lem:rec_basis_criterion} are key results to this end.
We discuss how the generalized dual distance bound (\Cref{prop:dual_dist_bound_general}) naturally leads to the study of non-systematic recovery matrices.
In~\Cref{sec:oval_codes} we study oval codes: since the region of systematic MDS matrices is known, we can compare systematic and non-systematic matrices in great detail.
In~\Cref{sec:designs} we consider codes supporting $q$-ary designs, for which we give a general result that describes the SRR (\Cref{thm:SRR_designs}).
Notable examples include the ternary Golay code and the Pless symmetry codes, for which we describe non-systematic recovery systems with a large maximum achievable rate.
Since for $q=2$ $q$-ary designs correspond to standard combinatorial designs, our results also apply to binary codes supporting designs.
Finally, in~\Cref{sec:max_rates_MDS} we outline a new connection between non-systematic recovery and bad configurations for list decoding, focusing on MDS codes.

\section{Coding Theory Preliminaries}\label{sec:preliminaries}

Throughout the paper, for $a,b\in\N$ with $a\leq b$ we let  $[a,b]=\{x\in\N\mid a\leq x\leq b\}$. We also write $[a]=[1,a]$ to further simplify the notation.
We denote by  $\F_q$ the finite field with $q$ elements and work with column vectors $\xbf=(x_1,\ldots,x_n)\in\F_q^n$, unless otherwise specified or clear from context.
$0_n$ and $1_n$ denote the all-zero and all-one vectors in $\F_q^n$, respectively.
The \textit{Hamming support} and \textit{Hamming weight} of $\xbf=(x_1,\ldots,x_n)\in\F_q^n$ are respectively
\begin{equation}
    \supp(\xbf)=\{j\in[n]\mid x_j\neq 0\}\quad \textnormal{ and } \quad \wH(\xbf)=|\supp(\xbf)|.
\end{equation}
The Hamming distance between $\xbf,\ybf\in\F_q^n$ is $\dH(\xbf,\ybf)=\wH(\xbf-\ybf)$.

A \textit{linear code} is a linear subspace $\Ccal\leqslant\F_q^n$, and a \textit{generator matrix} for $\Ccal$ is a matrix $\Gbf\in\F_q^{k\times n}$ whose rows form a basis for $\Ccal$.
We say that a matrix is (partially) \textit{systematic} if the set of its columns contains (some of) the standard basis vectors of $\F_q^k$; for the scope of this paper, it is not necessary to fix the positions of the systematic columns.
We denote by $\langle\Gbf\rangle$ the code generated by a matrix $\Gbf$, that is its rowspace.
More in general, $\langle\xbf_1,\ldots,\xbf_k\rangle$ denotes the vector space generated by the vectors $\xbf_1,\ldots,\xbf_k\in\F_q^n$.
The \textit{minimum (Hamming) distance} of a code $\Ccal$ is denoted by
$d(\Ccal)$, or simply $d$.
The standard notations $[n,k,d]_q$ or $[n,k]_q$ for the parameters of $\Ccal$ are used.

The \textit{dual code} of a code $\Ccal$ is
$\Ccal^\perp=\{\xbf\in\F_q^n\mid\forall \cbf\in\Ccal,\;\cbf\cdot\xbf=0\}$, where $\cbf\cdot\xbf$ denotes the standard inner product on $\F_q^n$. 
A generator matrix $\Hbf$ for $\Ccal^\perp$ is called a \textit{parity check matrix} for $\Ccal$. By definition, generator and parity-check matrices are full rank in this paper.
The \textit{dual distance} of $\Ccal$ is the minimum distance of $\Ccal^\perp$, denoted by $d^\perp$.
A code $\Ccal$ is \textit{projective} if its dual distance is strictly greater than 2; this is equivalent to not having two proportional columns in one (and thus every) generator matrix.

The \textit{distance} between $\xbf\in\F_q^n$ and a code $\Ccal$ is $\dH(\xbf,\Ccal)=\min\{\dH(\xbf,\cbf)\mid\cbf\in\Ccal\}$, and the \textit{covering radius} of $\Ccal$ is
\begin{equation}
    \rho(\Ccal)=\max\{\dH(\xbf,\Ccal)\mid\xbf\in\F_q^n\}.
\end{equation}
The \textit{weight distribution} of $\Ccal$ is the $(n+1)$-uple $A(\Ccal)=(A_0,\ldots,A_n)$, where $A_i=|\{\cbf\in\Ccal\mid\wH(\cbf)=i\}|$.
We refer the reader to~\cite {macwilliams1977theory} for a standard reference on the algebraic theory of error-correcting codes.

\section{The Service Rate Region}\label{sec:standard_SRR}

In this section, we present the Service Rate Region and the background needed to understand the results of this paper.
We consider the following data storage problem: $k$ data objects are stored with redundancy on a DSS with $n\geq k$ servers, from which they will later be retrieved.
Users request different objects at varying rates.
We evaluate different redundancy strategies, especially their ability to handle variations in request volumes for each file.
In this context, coding has emerged as an alternative to pure object replication across servers.
The Service Rate Region (SRR) is a newly introduced metric that measures and compares different redundancy strategies~\cite{aktacs2017service,aktacs2021service}.

We assume both data objects and server contents to be elements of a finite field $\F_q$, and that each server can store an \mbox{$\F_q$-linear} combination of the data objects.
The redundancy strategy is then specified by a $k\times n$ full-rank matrix $\Gbf=(\gbf_1|\ldots|\gbf_n)$: for each $j\in[n]$, the coefficients of $\gbf_j\in\F_q^k$ are the coefficients of the linear combination stored in server $j$.
Let $\mbf=(m_1,\ldots,m_k)\in\F_q^k$ be the $k$-uple of data objects to be stored. 
The $n$-uple $\cbf=(c_1,\ldots,c_n)$ of server contents is then obtained as
\begin{equation}
    \cbf=(c_1,\ldots,c_n)=\begin{pmatrix}
        m_1,\ldots,m_k
    \end{pmatrix}\begin{pmatrix}
        g_{1,1} & \ldots & g_{1,n}\\
        \ldots & \ldots & \ldots\\
        g_{k,1} & \ldots & g_{k,n}
    \end{pmatrix}=\mbf\Gbf.
\end{equation}
A server storing an exact copy of one of the data objects is called \textit{systematic}.
In this work, we focus on projective codes: 
This means that each data object has at most one systematic server.
Systems with higher amounts of replication are also relevant in coded distributed storage, especially for practical applications involving hot data~\cite{wei2018new}.
The study of their SRR is anyway beyond the scope of this paper: see~\cite[Sec. 5]{alfarano2024service} for some first results regarding the SRR of storage systems with multiple systematic servers.

A user wanting to retrieve $m_i$ from the coded DSS contacts a subset of the servers, downloads their contents, and uses them to recover the desired object.
The following definition formalizes which subsets of servers can be contacted to accomplish the task.
\begin{definition}\label{def:recovery_set_system}
    Let $\Gbf$ be a $k\times n$ full-rank matrix with coefficients in $\F_q$.
    A set $R\subseteq[n]$ is a \textit{recovery set} for object $m_i$, $i\in[k]$, if $\ebf_i\in\langle\gbf_j\mid j\in R\rangle$.
    Let $\Rcal^\text{all}_i(\Gbf)$ denote the collection of all recovery sets for~$i$. 
    The \textit{minimal} recovery sets are the sets in $\Rcal^\text{all}_i(\Gbf)$ that are also minimal by inclusion:
    \begin{equation}
        \Rcal_i(\Gbf)=\{R\in\Rcal^\text{all}_i(\Gbf)\mid R\subseteq S\subseteq[n]\Rightarrow S\notin\Rcal^\text{all}_i(\Gbf)\}.
    \end{equation}
    The \textit{recovery system} of $\Gbf$ is the $k$-uple $\Rcal(\Gbf)=(\Rcal_1(\Gbf),\ldots,\Rcal_k(\Gbf))$.
\end{definition}
It can be seen that $m_i$ is a linear combination of the contents of the servers indexed by $j\in R$ if and only if $R\in\Rcal^\text{all}_i(\Gbf)$.
Moreover, it is natural to consider only minimal recovery sets; see~\cite[Proposition~1.8]{alfarano2024service}.
Since obtaining a standard basis vector $\ebf_i\in\F_q^k$ as a linear combination of the columns of $\Gbf$ is equivalent to recovering $m_i$ from the corresponding server contents, we treat the $\ebf_i$'s as data objects.

In this framework, multiple users attempt to recover the data objects simultaneously. 
The servers' ability to handle many concurrent requests then becomes the system's main computational bottleneck.
Two main models capture the server capacity constraint: the queueing model and the bandwidth model~\cite[Sec. II.B]{aktacs2021service}.
Mathematically, they are equivalent; see~\cite[Sec. 1.2]{alfarano2024service}.
We consider the bandwidth model, with each server processing requests with a maximum cumulative (normalized) rate of 1.
The cumulative rate of requests for object $i\in[k]$ across different users is a positive real number $\lambda_i\in\R_{\geq 0}$.

The model imposes limitations on the possible $k$-tuples $(\lambda_1,\ldots,\lambda_k)$ of cumulative request rates that the system can serve.
These limitations are formalized using the recovery system of $\Gbf$ and described by the Service Rate Region polytope.
\begin{definition}\label{def:SRR}
    A vector $(\lambda_1,\ldots,\lambda_k)\in\R^k$ is \textit{supported} by $\Rcal(\Gbf)$ if there exists a collection of positive numbers $
    \{\lambda_{i,R}\in\R_{\geq0}\mid i\in [k],R\in\Rcal_i\}$, called \textit{feasible allocation}, such that
    \begin{empheq}[left = \empheqlbrace]{alignat=3}
        \sum_{R\in\Rcal_i}\lambda_{i,R}=\lambda_i\quad&\mbox{for all $i\in [k]$,}\\
        \sum_{i=1}^k\sum_{\substack{R\in\Rcal_i: j\in R}}\lambda_{i,R}\leq 1\quad&\mbox{for all  $j\in[n]$}\label{eq:capacity_bound}.
    \end{empheq}
    The \textit{Service Rate Region} of $\Rcal(\Gbf)$ (or equally, of $\Gbf$) is the set $\Lambda(\Rcal(\Gbf))=\Lambda(\Gbf)$ of all vectors that are supported by $\Rcal(\Gbf)$.
\end{definition}
The \textit{Integral} SRR of $\Gbf$ (ISRR) is the set of points in $\Lambda(\Gbf)$ that are supported by a feasible allocation whose coefficients are all integers~\cite[Sec. VI.E]{aktacs2021service}.

In general, $\Lambda(\Gbf)$ is a $k$-dimensional polytope whose full description involves a large number of inequalities.
Several parameters capture relevant properties of the SRR~\cite[Sec. 4]{alfarano2024service}.
The reader should keep in mind that, although we define them as functions of $\Gbf$ for notational convenience, they are actually parameters of $\Lambda(\Gbf)$.
\begin{definition}\label{def:parameters_SRR}
    Let $\Gbf$ be a $k\times n$ full-rank matrix, and $\epsilon_i\in\R^k$ denote the $i^\textnormal{th}$ standard basis vector. 
    We let
    \begin{align}
        \lambda_i^*(\Gbf)&=\lambda_i^*(\Lambda(\Gbf))=\max\{x\in\R\mid x\epsilon_i\in\Lambda(\Gbf)\}\, =\text{\textbf{ maximum achievable rate} for }m_i,\\
        \lambda^*(\Gbf)&=\lambda^*(\Lambda(\Gbf))=\max\{\lambda_i^*(\Gbf)\mid i\in[k]\},\\
        \delta(\Gbf)&=\delta(\Lambda(\Gbf))=\min\{\lambda_i^*(\Gbf)\mid i\in[k]\},\\
        \lambda(\Gbf)&=\lambda(\Lambda(\Gbf))=\max\left\{\sum_{i=1}^k\lambda_i\mid \lambda=(\lambda_1,\ldots,\lambda_k)\in\Lambda(\Gbf)\right\}=\textbf{ max-sum capacity}.
    \end{align}
\end{definition}
One goal of this paper is to maximize $\lambda^*(\Gbf)$ and $\delta(\Gbf)$ by varying $\Gbf$ among the generator matrices of a given code.
Clearly $\delta(\Gbf)\leq\lambda^*(\Gbf)\leq\lambda(\Gbf)$, and in this paper we will see examples where some of these parameters coincide.
\begin{definition}\label{def:balanced_SRR}
    The polytope $\Lambda(\Gbf)$ is \textit{balanced} if $\delta(\Gbf)=\lambda^*(\Gbf)$.
\end{definition}
It is possible to define the parameter $\lambda_i^*(\Gbf)$ explicitly using only the recovery sets for the $i^\textnormal{th}$ object; this will be useful in the following.
We have
\begin{equation}\label{eq:lambda_i^*_def}
    \lambda_i^*(\Gbf)=\max\sum_{R\in\Rcal_i(\Gbf)}\lambda_{R},
\end{equation}
subject to $\lambda_R\geq 0$ for every $R\in\Rcal_i(\Gbf)$ and, for  every $j\in[n]$,
\begin{equation}
    \sum_{\{R\in\Rcal_i(\Gbf) \, : \, j\in R\} }\lambda_R\leq 1.
\end{equation}

The large number of inequalities in the SRR definition often makes determining~$\Lambda(\Gbf)$ computationally intractable.
For this reason, we also describe the SRR using bounds,  the most fundamental of which is the Total Capacity Bound.
\begin{lemma}[\text{\cite[Lemma 5.1]{alfarano2024service}}]\label{lemma:total_capacity_bound}
    Let $\{\lambda_{i,R}\in\R\mid i\in [k],R\in\Rcal_i\}$ be a feasible allocation for a point in~$\Lambda(\Gbf)$, then
    \begin{equation}
        \sum_{i=1}^k\sum_{R\in\Rcal_i}\lambda_{i,R}|R|\leq n.
    \end{equation}
\end{lemma}
Applying this result to systematic matrices yields the Dual Distance Bound.
\begin{proposition}[\text{\cite[Thm.~5.3]{alfarano2024service}}]\label{prop:dual_dist_bound}
    Assume $\Gbf$ is a systematic matrix, $\Ccal=\langle\Gbf\rangle$ and let $d^\perp=d(\Ccal^\perp)$.
    If $(\lambda_1,\ldots,\lambda_k)\in\Lambda(\Gbf)$ then
    \begin{equation}
        \sum_{i=1}^k\left(\min\{\lambda_i,1\}+(d^\perp-1)\max\{0,\lambda_i-1\}\right)\leq n.
    \end{equation}
\end{proposition}
The dual distance bound imposes the following limitations on the parameters of the SRR of a systematic matrix $\Gbf$.
\begin{corollary}
    If $\Gbf$ is systematic, then we have $\lambda^*(\Gbf)\leq1+\frac{n-1}{d^\perp-1}$ and $\lambda(\Gbf)\leq k+\frac{n-k}{d^\perp-1}$.
\end{corollary}
Bounds are also expressed in the form of simple polytopes that contain or are contained by the SRR; such polytopes are called outer and inner bounds, respectively.
In particular, standard simplices are often used as bounds.
\begin{definition}
    Let $k\in\N$ and $r\in\R_{>0}$, then the $k$-dimensional standard simplex of edge size $r$ is the polytope
    \begin{equation}
        \Delta_k(r)=\left\{\xbf\in\R_{\geq0}^k\mid\sum_{i=1}^kx_i\leq r\right\}.
    \end{equation}
\end{definition}
The reader can check that for every matrix $\Gbf$ we have $\Delta_k(\delta(\Gbf))\subseteq\Lambda(\Gbf)$ and $\Lambda(\Gbf)\subseteq\Delta_k(\lambda(\Gbf))$. Furthermore, these are the largest and smallest standard simplices with this property, respectively.

In addition to describing the SRR of a matrix $\Gbf$, it is also interesting to consider how efficiently a given allocation supports a request vector (that is, a point in the SRR).
The normalized cost of $\lambda\in\Lambda(B,\Gbf)$ is a metric introduced in~\cite[Sec. VIII]{aktacs2021service} for this purpose.
\begin{definition}
    If $\lambda=(\lambda_1,\ldots,\lambda_k)$ is supported by an allocation $\{\lambda_{i,R}\mid i\in[k],R\in\Rcal_i\}$, the normalized cost is
    \begin{equation*}
        C(\lambda)=\frac{\sum_{i=1}^k\sum_{R\in\Rcal_i}\lambda_{i,R}|R|}{\sum_{i=1}^k\lambda_i}.
    \end{equation*}
\end{definition}
As a rule of thumb, given two allocations supporting the same point of the SRR, prefer the one with the smallest normalized cost.

The following example illustrates some of the notions considered so far.
\begin{example}\label{example:simplex_code_SRR}
    The SRR of binary Simplex codes is described by~\cite[Thm.3, VI.D]{aktacs2021service}.
    In particular, for the $[7,3]_2$ Simplex code $\Scal$ with generator matrix
    \begin{equation}
        \Gbf=\begin{pmatrix}
            1&0&0&1&1&0&1\\
            0&1&0&1&0&1&1\\
            0&0&1&0&1&1&1
        \end{pmatrix},
    \end{equation}
    we have
    \begin{align}
        \Rcal_1(\Gbf)&=\{\{1\}, \{2, 4\}, \{3, 5\}, \{6, 7\}, \{3, 4, 6\}, \{2, 5, 6\}, \{2, 3, 7\}, \{4, 5, 7\}\},\\
        \Rcal_2(\Gbf)&=\{\{2\}, \{1, 4\}, \{3, 6\}, \{5, 7\}, \{3, 4, 5\}, \{1, 5, 6\}, \{1, 3, 7\}, \{4, 6, 7\}\},\\
        \Rcal_3(\Gbf)&=\{\{3\}, \{1, 5\}, \{2, 6\}, \{4, 7\}, \{2, 4, 5\}, \{1, 4, 6\}, \{1, 2, 7\}, \{5, 6, 7\}\}.
    \end{align}
    The above mentioned result from \cite{aktacs2021service} implies that $\Lambda(\Gbf)=\Delta_3(4)$, and it is easy to check then that $\lambda_1^*(\Gbf)=\lambda_2^*(\Gbf)=\lambda_3^*(\Gbf)=\lambda^*(\Gbf)=\delta(\Gbf)=4$.
    Hence, $\Lambda(\Gbf)$ is balanced.
    In particular, every point of $\Lambda(\Gbf)$ is supported by an allocation using only sets of size 1 and 2.
    Thus, if $\lambda\in\Lambda(\Gbf)$, there is a feasible allocation supporting it with $1\leq C(\lambda)\leq 2$.
\end{example}

\section{Changing the Basis}\label{sec:general_SRR}
In this section, we generalize the SRR framework and show that working with non-systematic matrices may yield better recovery properties than systematic matrices that generate the same code.
We also discuss the consequences of these improvements to two related topics: Private Information Retrieval (PIR) codes and One-Step Majority Logic Decoding (1S-MLD) algorithms.

We begin by observing that, at least from a mathematical standpoint, it is somewhat arbitrary to study recovery sets with respect to the vectors of the standard basis of $\F_q^k$.
In other words, we can replace $\ebf_i$ with any \smash{$\bbf\in\F_q^k\setminus\{0\}$} in~\Cref{def:recovery_set_system}.
To get a sensible notion of recovery systems, we then pick $k$ linearly independent vectors $\bbf_1,\ldots,\bbf_k\in\F_q^k$ and use them in place of the standard basis vectors $\ebf_1,\ldots,\ebf_k$.
We obtain the following generalization of~\Cref{def:recovery_set_system}.
\begin{definition}\label{def:recovery_set_system_generalized}
    Let $\Gbf$ be a $k\times n$ full-rank matrix over $\F_q$ and $\bbf\in\F_q^k\setminus\{0\}$.
    A recovery set for $\bbf$ is any subset $R\subseteq[n]$ such that $\bbf\in\langle\gbf_j\mid j\in R\rangle$.
    The set of (minimal) recovery sets for $\bbf$ is denoted by $\Rcal^\textnormal{all}(\bbf,\Gbf)$ ($\Rcal(\bbf,\Gbf)$).
    Let $B=(\bbf_1,\ldots,\bbf_k)$ be a basis of $\F_q^k$.
    The recovery system of $B$ with respect to $\Gbf$ is
    \begin{equation}
        \Rcal(B,\Gbf)=(\Rcal(\bbf_1,\Gbf),\ldots,\Rcal(\bbf_k,\Gbf)).
    \end{equation}
    We call $B$ the \textit{recovery basis}.
\end{definition}
By extension, we refer to the vectors $\bbf\in\F_q^k$ whose recovery is being studied as \textit{data objects}, or simply \textit{objects}.
The dependence on the recovery basis $B$ carries on straightforwardly to the definition of SRR, by replacing $\Rcal(\Gbf)$ with $\Rcal(B,\Gbf)$ in~\Cref{def:SRR}.
The recovery basis is then introduced in the SRR notation the same way it appears in~\Cref{def:recovery_set_system_generalized}, meaning we will work with polytopes
\begin{equation}
    \Lambda(B,\Gbf)=\Lambda(\Rcal(B,\Gbf)).
\end{equation}
For the recovery system to work in the context of a storage scheme, recovery sets must be computed with respect to the standard basis $E=(\ebf_1,\ldots,\ebf_k)$.
This does not interfere with our coding-theoretic study of the recovery process with respect to arbitrary bases, as the following result shows.
\begin{lemma}\label{lemma:change_of_basis}
    Let $B$ be a basis of $\F_q^k$, $\Gbf$ be a $k\times n$ full-rank matrix over $\F_q$ and $\Ccal=\langle\Gbf\rangle$.
    Then there is a generator matrix $\Gbf'$ for $\Ccal$ such that 
    \begin{equation}
        \Rcal(B,\Gbf)=\Rcal(E,\Gbf'),
    \end{equation}
    where $E$ is the standard basis of $\F_q^k$.
\end{lemma}
\begin{proof}
    Let $\Bbf=(\bbf_1|\ldots|\bbf_k)$ be the matrix whose columns are the vectors of $B$. Then $\Gbf'=\Bbf^{-1}\Gbf$ is still a generator matrix for $\Ccal$, and it can be checked that $R\in\Rcal_i(B,\Gbf)\iff R\in\Rcal_i(E,\Gbf')$ for every $i\in[k]$.    
\end{proof}
In other words, it is equivalent to fix $\Gbf$ and vary the recovery basis $B$, and to study the recovery systems (and hence the SRR) of all possible generator matrices of $\Ccal=\langle\Gbf\rangle$.
The notation $\Lambda(\Gbf)$ is still used for the SRR of $\Gbf$ with respect to the standard basis of $\F_q^k$: $\Lambda(\Gbf)=\Lambda(E,\Gbf)$. 
This maintains coherence with the literature.

A data object $\bbf$ is systematic with respect to $\Gbf=(\gbf_1|\ldots|\gbf_n)$ if $\bbf=\gbf_j$ for some $j$.
Clearly, this notion generalizes the notion of systematic servers in the context of~\Cref{sec:standard_SRR}: if the recovery basis $B$ consists entirely of systematic data objects, then the matrix $\Gbf'$ of~\Cref{lemma:change_of_basis} will be systematic.
Since we focus on projective codes, each data object can have at most one systematic server.

In the study of the SRR, the size of the smallest recovery sets of a given object plays an important role.
\begin{definition}\label{def:G-weight}
    The $\Gbf$-\textit{weight} of a vector $\bbf\in\F_q^k$ with respect to a full-rank matrix $\Gbf\in\F_q^{k\times n}$ is $\wH_\Gbf(\bbf)=\min\{|R| \, : \,  R\in\Rcal(\bbf,\Gbf)\}$.
\end{definition}
The following lemma shows that the minimal recovery sets of an arbitrary vector $\bbf$ lie in a set with a nice coding-theoretic description.
\begin{lemma}\label{lem:dual_code_cosets}
    Let $\bbf\in\F_q^k\setminus\{0\}$ and $\Gbf$ be a $k\times n$ full-rank matrix.
    Let $\Ccal=\langle\Gbf\rangle$, choose any $\vbf\in\F_q^n$ such that $\Gbf\vbf=\bbf$.
    Then
    \begin{equation}
        \Rcal^\textnormal{min}(\bbf,\Gbf)\subseteq\{\supp(\xbf)\mid\xbf\in\vbf+\Ccal^\perp\}\subseteq\Rcal^\textnormal{all}(\bbf,\Gbf).
    \end{equation}
    In particular, $\wH_\Gbf(\bbf)=\min\{\wH(\xbf)\mid\xbf\in\vbf+\Ccal^\perp\}=\dH(\vbf,\Ccal^\perp)$ and for every $S,T\in\Rcal^\textnormal{min}(\bbf,\Gbf)$ we have $|S|+|T|\geq d^\perp$.
\end{lemma}
\begin{proof}
    If $R\in\Rcal^\textnormal{min}(\bbf,\Gbf)$, there exist coefficients $u_j\in\F_q$, $i\in R$ such that $\bbf=\sum_{j\in R}u_j\gbf_j$.
    Let $\alpha_j=0$ for all $j\in[n]\setminus R$, and $\ubf=(u_1,\ldots,u_n)\in\F_q^n$; then $R=\supp(\alpha)$ and we have $\Gbf\ubf=\bbf=\Gbf\vbf$, which is equivalent to $\ubf\in\vbf+\Ccal^\perp$. 
    This implies the first containment.
    For the second containment, let $\xbf\in\vbf+\Ccal^\perp$, then $\Gbf\xbf=\Gbf\vbf=\bbf$, implying $\supp(\xbf)\in\Rcal^\textnormal{all}(\bbf,\Gbf)$.
    Let $S,T\in\{\supp(\xbf)\mid\xbf\in\vbf+\Ccal^\perp\}$, and let $\ubf_S,\ubf_T\in\vbf+\Ccal^\perp$ have support $S$ and $T$ respectively.
    Then
    \[
    d^\perp\leq \wH(\ubf_S+\ubf_T)\leq\wH(\ubf_S)+\wH(\ubf_T)=|S|+|T|.
    \]
    Since $\Rcal^\textnormal{min}(\bbf,\Gbf)\subseteq\{\supp(\xbf)\mid\xbf\in\vbf+\Ccal^\perp\}$, this proves the second part of the statement.
\end{proof}
From this point of view, when $\Gbf$ is systematic, we find that the recovery sets of $\Rcal^\textnormal{min}(\Gbf)=\Rcal^\textnormal{min}(E,\Gbf)$ correspond to the minimal supports of words in certain cosets of weight 1 of $\Ccal^\perp$.
Moreover, from~\Cref {lem:dual_code_cosets} we immediately have the following Corollary.
\begin{corollary}\label{cor:cov_radius}
    For every $\bbf\in\F_q^k$ we have $\wH_\Gbf(\bbf)\leq\rho(\Ccal^\perp)$.
\end{corollary}
See~\cite{ly2026serviceMDS} for an example of partially non-systematic matrices where some objects have $\Gbf$-weight meeting the bound of~\Cref{cor:cov_radius}.

To measure the performance of the recovery of general (non-systematic) objects, we extend the definition of al $\lambda_i^*(\Gbf)$ from~\Cref{def:parameters_SRR} to arbitrary objects using~\Cref{eq:lambda_i^*_def}.
\begin{definition}
    Let $\Gbf\in\F_q^{k\times n}$, $\rank(\Gbf)=k$ and $\bbf\in\F_q^k$.
    The maximum achievable rate for $\bbf$ is
    \begin{equation}
        \lambda^*(\bbf,\Gbf)=\max\sum_{R\in\Rcal(\bbf,\Gbf)}\lambda_R   
    \end{equation}
    subject to $\lambda_R\geq 0$ for every $R$ and, for every $j\in[n]$,
    \begin{equation}
        \sum_{R\in\Rcal(\bbf,\Gbf):j\in R}\lambda_R\leq 1.
    \end{equation}
\end{definition}
With this definition, we have $\lambda_i^*(\Gbf)=\lambda^*(\ebf_i,\Gbf)$.

From~\Cref{lem:dual_code_cosets}, we know that a matrix's recovery properties are related to the covering properties of the associated dual code.
In the sequel (especially \Cref{sec:designs}), we will show ways to find large sets $V\subseteq\F_q^n$ such that for every $\vbf\in V$, the object $\bbf=\Gbf\vbf$ has good recovery properties.
Notice that for two distinct $\vbf_1,\vbf_2\in V$ we may have $\Gbf\vbf_1=\bbf=\Gbf\vbf_2$. 
More generally, the map $\vbf\rightarrow\bbf=\Gbf\vbf$ is surjective, and the images of linearly independent vectors in $\F_q^n$ may be linearly dependent in $\F_q^k$.
The following lemma provides a criterion for determining whether the set $B_V=\{\bbf=\Gbf\vbf\mid\vbf\in V\}$ contains a recovery basis.
\begin{lemma}\label{lem:rec_basis_criterion}
    Let $\Ccal=\langle\Gbf\rangle$, $V\subseteq\F_q^n$ and $B_V=\{\bbf=\Gbf\vbf\mid\vbf\in V\}$. 
    The maximum number $t$ of linearly independent vectors in $B_V$ is
    \begin{equation}
        t=k-\dim(\Ccal\;\cap\langle\vbf\mid \vbf\in V\rangle^\perp).
    \end{equation}
    In particular,  $B_V$ contains a recovery basis for $\Gbf$ if and only if $\Ccal\cap\langle\vbf\mid\vbf\in V\rangle^\perp=\{0_n\}$.
\end{lemma}
\begin{proof}
    Let $\Bcal=\langle\bbf\mid\bbf\in B_V\rangle\subseteq\F_q^k$. 
    Then we have $t=\dim (\Bcal)$, and $B_V$ contains a recovery basis if and only if $t=k$.
    We show that $\Ccal\;\cap\langle\vbf\mid \vbf\in V\rangle^\perp=\{\mathbf u\mathbf G:\mathbf u\in\mathcal B^\perp\}$. 
    Let $\ubf\in \mathbb{F}_2^k$, then we have $\ubf\Gbf \in \Ccal$, and $\ubf\Gbf$ is in $\langle\vbf\mid \vbf\in V\rangle^\perp$ if and only if $0=\ubf G\cdot \vbf = \ubf\cdot G\vbf$, which is equivalent to $\ubf\in\Bcal^\perp$.
    Taking dimensions, we have
    \begin{equation*}
        t=\dim(\Bcal)=k-\dim(\Bcal^\perp)=k-\dim(\Ccal\;\cap\langle\vbf\mid \vbf\in V\rangle^\perp)
    \end{equation*}
    as desired.
    It follows that $B_V$ contains a recovery basis if and only if $\dim(\Ccal\;\cap\langle\vbf\mid \vbf\in V\rangle^\perp)=0$, proving the last part of the statement.
\end{proof}

We now show how the maximum achievable rates can improve when using non-systematic objects.
The rationale behind the proof of the dual distance bound is that, if $d(\Ccal^\perp)=d^\perp$, then the smallest support size in a weight-1 coset of $\Ccal^\perp$ is exactly $d^\perp-1$.
A similar argument applies to cosets of any other weight, yielding the following generalization of the dual distance bound.
\begin{proposition}\label{prop:dual_dist_bound_general}
    Let $\Gbf$ be the generator matrix of a $ k$-dimensional code $\Ccal$ with dual distance $d^\perp$.
    Let $B=(\bbf_1,\ldots,\bbf_k)$ be a recovery basis, and $s_i=\wH_\Gbf(\bbf_i)$ for $i=1,\ldots,k$. 
    If $(\lambda_1,\ldots,\lambda_k)\in\Lambda(B,\Gbf)$, then
    \begin{equation}
        \sum_{i=1}^k\left(\min\{\lambda_i,1\}s_i+\max\{0,\lambda_i-1\}(d^\perp-s_i)\right)\leq n.
    \end{equation}
\end{proposition}
\begin{proof}
    Let $\{\lambda_{i,R}\mid R\in\Rcal(\bbf_i,\Gbf)\}$ be a feasible allocation for $(\lambda_1,\ldots,\lambda_k)$.
    By~\Cref{lem:dual_code_cosets}, we have that $\Rcal(\bbf_i,\Gbf)$ contains one set of size $s_i$, and all other sets have size larger than $\max\{d^\perp-s_i,s_i\}$ for every $i\in[k]$.
    Hence by~\Cref{lemma:total_capacity_bound} we have
    \begin{align}
        n&\geq\sum_{i=1}^k\sum_{R\in\Rcal(\bbf_i,\Gbf)}\lambda_{i,R}|R|\geq\sum_{i=1}^k\min\{\lambda_i,1\}s_i+\max\{0,\lambda_i-1\}\max\{d^\perp-s_i,s_i\}\\
        &\geq\sum_{i=1}^k\min\{\lambda_i,1\}s_i+\max\{0,\lambda_i-1\}(d^\perp-s_i),
    \end{align}
    as desired.
\end{proof}
The above expression suggests using non-systematic matrices to achieve higher served-request rates, as follows.
Consider, for simplicity, a vector of requests of the form $(\lambda_1,0,\ldots,0)$.
For vectors of this form, the above bound reduces to $\min\{\lambda_1,1\}s_1+\max\{\lambda_1-1,0\}(d^\perp-s_1)\leq n$, and then $s_1$ and $d^\perp-s_1$ can be viewed as the \say{costs} paid to serve the respective parts of the total requested rate $\lambda_1$.
If $\lambda_1\leq 1$ we have that $\min\{\lambda_1,1\}=\lambda_1$ and $\max\{0,\lambda_i-1\}=0$, meaning having a smaller $s_1$ will result in higher possible values of $\lambda_1$.
On the other hand, if $\lambda_1>1$ then the price to pay to serve $\max\{0,\lambda_1-1\}=\lambda_1-1$ decreases with $s_1$.
To maximize $\lambda_1$, a larger $s_1$ could yield a larger possible $\lambda_1$.
This heuristic extends straightforwardly to request vectors with multiple nonzero components.
In practical terms, this also means that the efficiency gains of non-systematic matrices are visible in the high-rate requests regime. 
\begin{remark}
In \cite[Thm. IV.11]{alfarano2022dual} a bound was introduced for potentially non-systematic matrices.
The result of \cite{alfarano2022dual} uses the weights of the dual code of a suitable extension of $\Ccal=\langle\Gbf\rangle$.
The main difference from our result is that we identify the tradeoff between $s_i$ and $d^\perp-s_i$, which motivates investigating non-systematic matrices for better recovery properties.
\end{remark}

  \subsection{Connections: PIR codes and MLD}
PIR protocols allow users to download one of many data objects stored in a database, without the database owner knowing which item they are downloading~\cite{fazeli2015codes}.
We describe the privacy-preserving access structure using linear codes.
A PIR code is a code having a generator matrix $\Gbf$ such that every message symbol can be recovered from many \textit{disjoint} recovery sets.
\begin{definition}\label{def:PIR_code}
    Let $\Ccal\leqslant\F_q^n$ be a $k$-dimensional linear code, then $\Ccal$ is a $t$-PIR code if there exists a generator matrix $\Gbf$ of $\Ccal$ such that for every $i\in[k]$, $\Rcal_i(\Gbf)$ contains a partition of $[n]$ with $t$ elements. 
\end{definition}
PIR codes are related to the Integral SRR~\cite[Proposition 4]{aktacs2021service}.
\begin{example}\label{example:simplex_code_PIR}
    Consider the recovery sets of the code $\Scal$ of~\Cref{example:simplex_code_SRR} again.
    We have 
    \begin{equation}
        \Rcal_1(\Gbf)\supseteq\{\{1\}, \{2, 4\}, \{3, 5\}, \{6, 7\}\},    
    \end{equation}
    which is a partition of $[7]$ in 4 disjoint sets.
    Since this property holds also for $\Rcal_2(\Gbf)$ and $\Rcal_3(\Gbf)$, it follows that $\Scal$ is a 4-PIR code.
\end{example}
We will use non-systematic matrices to determine that certain codes are $t$-PIR with large $t$.

Majority Logic Decoding (MLD) is a broad class of low-complexity error-correction algorithms first introduced in~\cite{massey1963threshold,reed1954class}.
We focus on One-Step MLD (1S-MLD) algorithms for message digit reconstruction and orthogonal parity checks, as they relate to SRR and PIR.
The general idea is as follows: let $\mbf=(m_1,\ldots,m_k)$ be a message sequence, and $\cbf=(c_1,\ldots,c_n)$ be its encoding using a matrix $\Gbf\in\F_q^{k\times n}$.
From the definition of the recovery set, we have that
\begin{equation}
    m_1=\sum_{j\in R}\alpha_jc_j\textnormal{ for some $\alpha_j\in\F_q$}\iff R\in\Rcal_1(\Gbf),
\end{equation}
meaning recovery sets correspond to linear equations (called parity checks in this context) that allow reconstruction of $m_1$.
Clearly, the same holds for every other $m_i$.
Two parity checks are \textit{orthogonal} if they involve disjoint sets of codeword digits, that is, if the corresponding recovery sets are disjoint.
We will mainly focus on algorithms where the parity checks for each message symbol are orthogonal.
The outcomes of the parity checks are called votes, and MLD simply outputs the value corresponding to the majority of the votes (for every digit).

If $\cbf$ is transmitted and received with errors, some equations will no longer produce the correct output.
This means that an MLD algorithm can decode exactly all the error patterns that affect strictly less than half of the equations in consideration.
The art of MLD is then to choose the smallest possible sets of equations yielding the highest possible error-correcting capability.
If error correction is the sole concern, there are many powerful variants of 1S-MLD: Rudolph introduced nonorthogonal parity checks~\cite{rudolf1967class}, and Ng considered the effect of multiple votes~\cite{ng1970rudolph}.
Algorithm complexity grows with the number of parity checks; most of the algorithms we show are 1S-MLD without repeated votes.
For more details on MLD algorithms, see~\cite{macwilliams1977theory,peterson1972error}.

The connection between 1S-MLD and the SRR was already explored in~\cite{ly2026optimum}, where the authors derived an optimal decoding algorithm using knowledge of recovery sets for Reed-Muller codes~\cite{ly2026serviceRM}.
In light of what was said above about SRR and PIR codes, it is not surprising that this connection exists: in fact, already in~\cite{fazeli2015codes} the authors showed that 1S-MLD and PIR codes are related.
\begin{example}\label{example:simplex_code_MLD}
    We consider again the code $\Scal$ of~\Cref{example:simplex_code_SRR}.
    From the structure of recovery sets, the following 4 linear equations for message symbol $m_1$ can be inferred:
    \begin{equation}
        m_1=c_1=c_2+c_4=c_3+c_5=c_6+c_7.
    \end{equation}
    The parity checks are orthogonal.
    Now assume that a single error occurs, meaning one of the $c_j$s is incorrect; then one of the 4 equations will give an incorrect estimate, but the other 3 (and hence, the majority) will be correct.
    Similar considerations apply to the other two symbols $m_2$ and $m_3$, yielding a 1S-MLD algorithm that corrects one error using 12 equations.
Notice that we did not consider equations from recovery groups of size 3.    
\end{example}

Naturally, MLD can also recover codeword digits in place of message digits, and 1S-MLD was initially developed in this context~\cite{rudolf1967class}.
The following is a standard bound for 1S-MLD algorithms recovering codeword digits.
\begin{proposition}\label{proposition:peterson_weldon_1SMLD}(\cite[Theorem 10.2]{peterson1972error})
    Let $\Ccal$ be an $[n,k,d]_q$ code with dual distance $d^\perp$. Then a~\mbox{1S-MLD} algorithm recovering codeword digits without repeated votes can correct at most $\big\lfloor\frac{n-1}{2(d^\perp-1)}\big\rfloor$ errors.
\end{proposition}
The reasoning of \Cref{prop:dual_dist_bound_general} and the following heuristic also apply to 1S-MLD algorithms for message symbols.
The general idea is roughly the same: The size of recovery sets corresponds to the number of terms in the equations, and we have a trade-off between the smallest and second smallest possible sizes for an equation.
\begin{proposition}\label{proposition:1S-MLD_upper_bound}
    Let $\Gbf$ be the generator matrix of a $[n,k,d]_q$ code $\Ccal$ with dual distance $d^\perp$.
    For $i\in[k]$, let $\Tcal_i\subseteq\Rcal_i(\Gbf)$ have the property that for every $R_1,R_2\in\Tcal_i$, we have $R_1\cap R_2=\emptyset$.
    Let $s_i=\min\{|R|\mid R\in\Tcal_i\}$ and $s=\min_{i\in[k]}s_i$. 
    Then the number of errors $e$ that can be corrected by 1S-MLD using the $\Tcal_i$'s as recovery groups is bounded by
    \begin{equation*}
        e\leq\bigg\lfloor\frac{n-s}{2(d^\perp-s)}\bigg\rfloor.
    \end{equation*}
\end{proposition}
\begin{proof}
    Let $t_i=|\Tcal_i|$ and $s_i$. Then, using the sets in each $\Tcal_i$ as parity check equations, we can correct at most $e$ errors, where $2e+1\leq t_i$ for every $i$.
    Since the sets in each $\Tcal_i$ are disjoint, by the same reasoning as~\Cref{prop:dual_dist_bound_general} we have $s_i+(t_i-1)(d^\perp-s_i)\leq n$. Therefore,
    \begin{align}
        e\leq\frac{t_i-1}{2}\leq\frac{n-s_i}{2(d^\perp-s_i)}\leq\frac{n-s}{2(d^\perp-s)}    
    \end{align}
as desired.
\end{proof}
In general, the comparison between~\Cref{proposition:1S-MLD_upper_bound} and \Cref{proposition:peterson_weldon_1SMLD} reads
\begin{equation}
    \frac{n-s}{2(d^\perp-s)}\geq\frac{n-1}{2(d^\perp-1)},
\end{equation}
meaning that non-systematic matrices offer the potential for better error correction.

So far, the results suggest that non-systematic matrices can outperform systematic ones.
In the following sections, we present mathematical arguments supporting this intuition and show that non-systematic matrices $\Gbf$ have especially desirable features for the SRR, PIR, and 1S-MLD.

\section{Oval codes}\label{sec:oval_codes}
Classical objects in finite geometry, ovals are sets of points in the projective plane with many interesting properties.
From the point of view of coding theory, ovals are connected to Maximum Distance Separable (MDS) codes~\cite[Ch. 12]{macwilliams1977theory} of maximum length.
In this section, we leverage the geometry of ovals to obtain non-systematic generator matrices for these codes, whose performance compares favorably to that of their systematic counterpart.
Our reference on ovals and their geometry is~\cite[Ch. 8]{hirschfeld1979projective}.
The main limitation of the oval code construction is that all oval codes have dimension 3.
We conclude the section with an explicit example of a doubly extended Reed-Solomon code with higher dimension and a non-systematic recovery system with larger maximum rates.
With this example, we also answer in the negative an open question of~\cite[Sec. VII.B.3]{aktacs2021service} on the ISRR.

Throughout this section, $\PG(2,q)$ denotes the projective plane over $\F_q$.
With a harmless abuse of notation, we identify a point $\pbf=(p_1:p_2:p_3)\in\PG(2,q)$ with a representative $\pbf=(p_1,p_2,p_3)\in\F_q^3$.
The choice of representative is irrelevant, and this avoids unnecessary notation.
\begin{definition}
    Let $t\in\N$. A $t$-arc in $\PG(2,q)$ is a set of $t$ points no three of which are collinear.
    An \textit{oval} is a $t$-arc of maximum size (meaning $t$ is the maximum value possible).
\end{definition}
When $q$ is even, ovals are also called hyperovals in the literature; following~\cite{hirschfeld1979projective}, we do \textit{not} use this terminology.
The cardinality of an oval is~\cite{bose1947mathematical}
\begin{equation}\label{eq:oval_size}
    m(2,q)=\begin{cases}
        q+2\quad\text{if $q$ is even,}\\
        q+1\quad\text{if $q$ is odd.}
    \end{cases}
\end{equation}
For the remainder of the Section, we let $n=m(2,q)$. Codes are constructed from ovals in the following way.
\begin{definition}
    Let $O=\{\pbf_1,\ldots,\pbf_n\}$ be an oval in $\PG(2,q)$, where \mbox{$\pbf_j=(p_{1j}:p_{2j}:p_{3j})$}.
    Let
    \begin{equation}
        \Gbf=(\pbf_1\mid\ldots\mid\pbf_n)=\begin{pmatrix}
            p_{11} & p_{12} & \ldots & p_{1n}\\
            p_{21} & p_{22} & \ldots & p_{2n}\\
            p_{31} & p_{32} & \ldots & p_{3n}\\
        \end{pmatrix},
    \end{equation}
    then $\Ccal_O=\langle\Gbf\rangle$ is an \textit{oval code}.
\end{definition}
Oval codes are well known to be MDS.
The dimension of these codes is always 3, while the length and field size are related by~\Cref{eq:oval_size}.
Clearly, oval codes and ovals are in one-to-one correspondence. A standard way to construct ovals is as follows.
\begin{proposition}\label{prop:oval_construction}
    Let $q$ be a prime power and $A=\{(1:x:x^2)\mid x\in\F_q\}$, then the set of points
    \begin{equation}
        O=\begin{cases}
            A\cup\{(0:0:1)\}&\text{if $q$ is odd,}\\
            A\cup\{(0:1:0),(0:0:1)\}&\text{if $q$ is even,}
        \end{cases}
    \end{equation}
    is an oval in $\PG(2,q)$.
\end{proposition}
The oval codes corresponding to this construction are called doubly extended Reed-Solomon codes in the literature.

When $q$ is odd, every oval is projectively equivalent to an oval of the form above.
When $q$ is even instead, ovals are described by ~\cite[Thm. 8.2.4]{hirschfeld1979projective}.
The geometric properties required in this work, which we outline below, are common to all ovals.
Therefore, we always use the construction of~\Cref{prop:oval_construction}, although our considerations also apply to other oval codes.
Hence, for the remainder of the section $\Gbf$ is the generator matrix of an oval code of the form $\Gbf=(\pbf_1\mid\ldots\mid\pbf_n)$, where $O=\{\pbf_1,\ldots,\pbf_n\}$ is an oval of the form described in~\Cref{prop:oval_construction} (the ordering of the points/columns of the matrix is not relevant). 

We now review the geometric properties of ovals we will need for our construction.
The following definition stems from the fact that no three points on an oval are collinear.
\begin{definition}
    Let $O\subseteq\PG(2,q)$ be an oval, then a line in $\PG(2,q)$ is \textit{external}, \textit{tangent} or \textit{secant} to~$O$ if it intersects~$O$ in 0, 1 or 2 points respectively.
\end{definition}
The points of $\PG(2,q)$ are classified according to the number of tangents to~$O$ on which they lie.
\begin{definition}
Let $O\subseteq\PG(2,q)$ be an oval.
    A point $\xbf\in\PG(2,q)$ is \textit{internal}, \textit{on $O$} or \textit{external} if it lies on 0, 1 or 2 tangents to~$O$, respectively.
\end{definition}
Every internal point $\xbf$ lies on $n/2$ secant lines (notice $m(2,q)$ is even, regardless of the parity of $q$). 
Consider now two distinct secants $\ell_1$ and $\ell_2$ through $\xbf$; we see that $\ell_1\cap O$ and $\ell_2\cap O$ must be disjoint, as otherwise $\ell_1$ and $\ell_2$ would have two points in common (and therefore would be the same line).
These facts imply the following elementary property, which will be key to our construction.
\begin{proposition}\label{prop:secants_incidence}
    Let $\bbf$ be an internal point with respect to an oval $O$.
    Let $L(\bbf)$ be the set of secants from $O$ to $\bbf$. Then $\{\ell\cap O\mid\ell\in L(\bbf)\}$ is a partition of $O$ in sets of size 2.
\end{proposition}

The following theorems are the main results of this section. 
They describe a non-systematic recovery basis $B$ for $\Gbf$ and the SRR $\Lambda(B,\Gbf)$.
\begin{theorem}\label{thm:internal_basis}
    Let $q\geq4$ be a prime power and let $\Ccal_O\leqslant\F_q^n$ be an oval code with generator matrix $\Gbf$.
    There exists a recovery basis $B=(\bbf_1,\bbf_2,\bbf_3)$ with the following properties:
    \begin{enumerate}
        \item $\wH_\Gbf(\bbf_i)=2$ for every $i\in[3]$;
        \item for every $i\in[3]$, $\Rcal^2(\bbf_i,\Gbf):=\{R\in\Rcal_i(\Gbf)\;:\; |R|=2\}$ is a partition of the set $[n]$.
        \end{enumerate}
\end{theorem}
\begin{proof}
    The proof relies on incidence arguments from projective geometry. All geometric results mentioned without proof are from the standard reference~\cite[Ch. 8]{hirschfeld1979projective}.
    Let $O=\{\pbf_1,\ldots,\pbf_n\}$ be an oval and $\Gbf=(\pbf_1\mid\ldots\mid\pbf_n)$ be a generator matrix for $\Ccal_O$.
    Let $\bbf$ be an internal point and $L(\bbf)$ be the set of secant lines through $\bbf$.
    Let $\ell\in L(\bbf)$, and $\ell\cap\Gcal=\{\pbf_a,\pbf_b\}$ for some $a,b\in[n]$.
    Since every point on~$\ell$ can be written as a linear combination of $\pbf_a$ and $\pbf_b$, we have $\{a,b\}\in\Rcal(\bbf,\Gbf)$.
    By~\Cref{prop:secants_incidence}, $\{\ell\cap O\mid\ell\in L(\bbf)\}$ is a partition of $O$ in sets of size 2.
    Then we have that $\Rcal(\bbf,\Gbf)$ contains a partition of $[n]$ in sets of size 2.
    We claim that there is a recovery basis made entirely of internal points.
    The proof is divided into two cases: $q$ even and $q$ odd.
    
    When $q$ is even, every point in $\PG(2,q)\setminus O$ is internal.
    Since the oval has cardinality $m(2,q)=q+2$, there are $q^2+q+1-(q+2)=q^2-1$ internal points.
    Since, for $q\geq 4$, we have $q^2-1> q+1$, not all of these points lie on a line; hence, there are 3 independent internal points.

    When $q$ is odd, we argue in the same way, with the exception that now we have to account for the presence of external points in $\PG(2,q)\setminus\Gcal$.
    The number of internal points in this case is $q(q-1)/2$, and we have $q(q-1)/2>q+1$ for every odd prime power $q\geq 5$.
    Since $q\geq 4$ by assumption and $q$ is odd, we deduce the existence of the desired three independent internal points.
\end{proof}
Any basis $B$ of $\F_q^3$ that is composed of internal points will be called \textit{internal}.
With the description of the recovery system of an internal basis $B$, we can describe the region $\Lambda(B,\Gbf)$ and some of its properties.
\begin{theorem}\label{thm:SRR_oval}
    Let $\Gbf$ be the generator matrix for an oval code in $\F_q^n$, and let $B$ be an internal basis for $\Gbf$.
    Then $\Lambda(B,\Gbf)=\Delta_3(n/2)$, and every point is supported by an allocation 
    \begin{equation}
        \{\lambda_{i,R}\mid i\in \{1,2,3\},\, R\in\Rcal_i(\Gbf)\}    
    \end{equation}
    such that $\lambda_{i,R}\neq0$ if and only if $|R|=2$.
\end{theorem}
\begin{proof}
    Since the dual distance of an oval code is $d^\perp=k+1=4$, from~\Cref{prop:dual_dist_bound_general} we get that every point $\lambda=(\lambda_1,\lambda_2,\lambda_3)\in\Lambda(B,\Gbf)$ satisfies
    \begin{equation}
        \sum_{i=1}^32\min{\lambda_i,1}+(4-2)\max\{\lambda_i-1,0\}=\sum_{i=1}^32\lambda_i\leq n,
    \end{equation}
    and hence the outer bound $\Lambda(B,\Gbf)\subseteq\Delta_3(n/2)$ for the SRR.
    The nonzero vertices of $\Delta_3(n/2)$ are $P_i=\frac{n}{2}\epsilon_i$, where $\epsilon_i$ is the $i^\textnormal{th}$ standard basis vector of $\R^3$.
    Consider the allocation
    \begin{equation}
        \lambda_{1,R}=\begin{cases}
            1\quad&\textnormal{if $R\in\Rcal_1^2(B,\Gbf)$,}\\
        0\quad&\textnormal{otherwise,}
        \end{cases}
    \end{equation}
    where $\Rcal_1^2(B,\Gbf)$ was defined in~\Cref{thm:internal_basis}.
    The allocation is feasible because the elements in $\Rcal_1^2(B,\Gbf)$ are disjoint, and supports the point
    \begin{equation}
        \bigg(\sum_{R\in\Rcal_1^2(B,\Gbf)}\lambda_{1,R},0,0\bigg)=(n/2,0,0)=\frac{n}{2}\epsilon_1.
    \end{equation}
Similarly, we show feasible allocations for the other two vertices using the sets $\Rcal_2^2(B,\Gbf)$ and $\Rcal_3^2(B,\Gbf)$.
    It follows that the vertices of $\Delta_3(n/2)$ are contained in $\Lambda(B,\Gbf)$, implying $\Delta_3(n/2)\subseteq\Lambda(B,\Gbf)$.
 Now consider a point $(\lambda_1,\lambda_2,\lambda_3)\in\Lambda(B,\Gbf)=\Delta_3(n/2)$; then the allocation
    \begin{equation}
        \lambda_{i,R}=\begin{cases}
            \frac{2\lambda_i}{n}\quad&\textnormal{if }i\in[3], \, R\in\Rcal_i^2(B,\Gbf),\\
            0\quad&\textnormal{otherwise,}
        \end{cases}
    \end{equation}
    is feasible, supports $\lambda$, and only uses sets of size 2, therefore concluding our proof.
\end{proof}
See~\Cref{fig:1} for a graphical representation of $\Lambda(\Gbf)$.
The following corollary is a straightforward consequence of the last part of~\Cref{thm:SRR_oval}.
\begin{corollary}
Let $\Gbf$ and $B$ as in Theorem~\ref{thm:SRR_oval}.
    Let $\lambda\in\Lambda(B,\Gbf)$, then $C(\lambda)=2$.
\end{corollary}
It is interesting that this cost is constant throughout the region: every point in the SRR is supported by an allocation using recovery sets of minimal size. 
For systematic matrices, the cost usually increases with the requested rates, because there is one recovery set of size 1 and all other recovery sets have size $d^\perp-1$ or more.

We now briefly turn to the explicit construction of an internal basis.
When $q$ is even, this is easy, since all points of $\PG(2,q)$ not contained in the oval are internal.
Hence, it suffices to find three linearly independent points not contained in the oval; they will form an internal basis.
When $q$ is odd instead, $\PG(2,q)\setminus O$ contains $q(q+1)/2$ external points, which we want to avoid.
In this case, we can use the fact that $O$ is a conic~\cite{segre1955ovals} with a known equation to speed up computations.
In fact, the oval $O=\{\pbf_1,\ldots,\pbf_n\}$ corresponding to the construction of~\Cref{prop:oval_construction} is the conic with equation $y_2^2-y_3y_1=0$.
In this case, internal points are characterized algebraically~\cite[Theorem 8.3.3]{hirschfeld1979projective} as follows: Point $\xbf=(x_1:x_2:x_3)$ is internal if and only if $x_2^2-x_1x_3$ is not a square in $\F_q$.
This gives a quick way to find internal points: Sample random points in $\PG(2,q)$ and apply the algebraic test until you find 3 independent internal points.
We use this property in the following example, which sums up the construction described in this section.
\begin{example}
    Let $q=7$, for which $n=m(2,q)=8$.
    Then $\alpha=3$ is a primitive element and the Vandermonde generator matrix for the $[n,3]_q$ extended Reed-Solomon code is
    \begin{equation*}
        \Gbf=\begin{pmatrix}
            1 & 1 & 1 & 1 & 1 & 1 & 1 & 0\\
            0 & 3 & 2 & 6 & 4 & 5 & 1 & 0\\
            0 & 2 & 4 & 1 & 2 & 4 & 1 & 1
        \end{pmatrix}.
    \end{equation*}
    Using the criterion outlined above, one checks that, e.g., the point $\bbf_1=(1:0:4)$ is internal, since, e.g., $0^2-4\cdot1=-4=3$, which is not a square in $\F_7$.
    The same holds for $\bbf_2=(1:0:2)$ and $\bbf_3=(1:1:2)$; in addition, the three points are linearly independent.
    It follows that $B=(\bbf_1,\bbf_2,\bbf_3)$ is an internal basis,
    and
    \begin{align}\label{eq:example_recovery_sets}
        \Rcal_1^2(\Gbf)&=\{\{4,5\},\{3,6\},\{2,7\},\{1,8\}\},\nonumber\\
        \Rcal_2^2(\Gbf)&=\{\{3,4\},\{2,5\},\{6,7\},\{1,8\}\},\\
        \Rcal_3^2(\Gbf)&=\{\{1,3\},\{2,5\},\{4,6\},\{7,8\}\}.\nonumber
    \end{align}
    Finally, we have $\Lambda(B,\Gbf)=\Delta_3(4)$, and by~\Cref{lemma:change_of_basis} the matrix
    \begin{equation}
        \Gbf'=\begin{pmatrix}
            1 & 1 & 1\\
            0 & 0 & 1\\
            4 & 2 & 2
        \end{pmatrix}^{-1}\Gbf=\begin{pmatrix}
            6 & 0 & 1 & 3 & 0 & 1 & 3 & 4\\
            2 & 5 & 5 & 6 & 4 & 2 & 4 & 3\\
            0 & 3 & 2 & 6 & 4 & 5 & 1 &0
        \end{pmatrix}
    \end{equation}
    has the standard basis $E$ as an internal basis, and can therefore be used in an actual storage recovery setting.
\end{example}
\paragraph{Comparison with systematic matrices.} 
We compare the region $\Lambda(B,\Gbf)$, where $B=\{\bbf_1,\bbf_2,\bbf_3\}$ is an internal basis, to its systematic counterpart.
To simplify the notation, we let $\Bbf=(\bbf_1|\bbf_2|\bbf_3)$ be the matrix having the internal basis vectors as columns, and $\Gbf'=\Bbf^{-1}\Gbf$ (see~\Cref{lemma:change_of_basis}).
Moreover, we let $\Sbf$ be a systematic generator matrix for $\Ccal_O=\langle\Gbf\rangle$, and look at the comparison between $\Lambda(\Gbf')$ and $\Lambda(\Sbf)$.
Since for every $q\geq 4$ we have $n=m(2,q)\geq 6=2\dim(\Ccal_O)$, the polytope $\Lambda(\Sbf)$ is described by~\cite[Sec. 6]{alfarano2024service}.
The following theorem compares the systematic and non-systematic regions.
\begin{theorem}\label{theorem:oval_comparison}
    Let $\Sbf$ and $\Gbf'$ be the matrices described above. The following holds:
    \begin{enumerate}
        \item if $q<11$, then neither $\Lambda(\Sbf)\subseteq\Lambda(\Gbf')$ or $\Lambda(\Gbf')\subseteq\Lambda(\Sbf)$;
        \item $q\geq11$, then $\Lambda(\Sbf)\subseteq\Lambda(\Gbf')$.
    \end{enumerate}
\end{theorem}
\begin{proof}
    By the above analysis, we have $\lambda(\Gbf')=n/2$ and $\lambda(\Sbf)=3+\frac{n-3}{3}$. Since $n=m(2,q)$, we have $6\leq n<11$ for $4\leq q<11$ and $n\geq 12$ for $q\geq 11$.
    It follows that
    \begin{equation}
        \lambda(\Sbf)-\lambda(\Gbf')=3+\frac{n-3}{3}-\frac{n}{2}=2-\frac{n}{6}\begin{cases}
            >0\quad&\textnormal{if $q<11$,}\\
            \leq0\quad&\textnormal{if $q\geq 11$.}
        \end{cases}
    \end{equation}
    Since $\Lambda(\Sbf)\subseteq\Delta_3(\lambda(\Sbf))$ and $\Lambda(\Gbf')=\Delta_3(\lambda(\Gbf'))$, this suffices to show part 2.
    Moreover, it also shows that $\Lambda(\Sbf)$ is not contained in $\Lambda(\Gbf')$ when $4\leq q<11$.
    Consider now the point $\lambda=(n/2,0,0)\in\Lambda(\Gbf')$; then
    \begin{equation}
        1+\left(\frac{n}{2}-1\right)(4-1)-n=\frac{n}{2}-2>0
    \end{equation}
    shows that $\lambda\notin\Lambda(\Sbf)$ by~\Cref{prop:dual_dist_bound}, concluding the proof of point 1.
\end{proof}
See~\Cref{fig:2} for a graphical comparison of the two regions when $q<11$.

\begin{figure}
    \centering
    \begin{subfigure}[b]{0.5\textwidth}
        \centering
        \begin{tikzpicture}%
	[x={(1.000000cm, 0.000000cm)},
	y={(0.000000cm, 1.000000cm)},
	z={(-0.300000cm, -0.300000cm)},
	scale=1.00000,
	back/.style={dashed, thin},
	edge/.style={color=orange!95!black, thick},
	facet/.style={fill=orange!95!black,fill opacity=0.500000},
	vertex/.style={inner sep=1pt,circle,draw=red!25!black,fill=red!75!black,thick}]
%
\coordinate (0.00000, 0.00000, 0.00000) at (0.00000, 0.00000, 0.00000);
\coordinate (0.00000, 0.00000, 3.00000) at (0.00000, 0.00000, 3.00000);
\coordinate (0.00000, 3.00000, 0.00000) at (0.00000, 3.00000, 0.00000);
\coordinate (3.00000, 0.00000, 0.00000) at (3.00000, 0.00000, 0.00000);

\draw[->, thin] (0,0,0) -- (4,0,0) node[below] {$\lambda_1$};
\draw[->, thin] (0,0,0) -- (0,4,0) node[left] {$\lambda_2$};
\draw[->, thin] (0,0,0) -- (0,0,4) node[right] {$\lambda_3$};

\draw[edge,back] (0.00000, 0.00000, 0.00000) -- (0.00000, 0.00000, 3.00000);
\draw[edge,back] (0.00000, 0.00000, 0.00000) -- (0.00000, 3.00000, 0.00000);
\draw[edge,back] (0.00000, 0.00000, 0.00000) -- (3.00000, 0.00000, 0.00000);

\node[vertex] at (0.00000, 0.00000, 0.00000) {};

\fill[style={fill=orange!95!black,fill opacity=0.500000}]
	(3.00000, 0.00000, 0.00000) --
	(0.00000, 0.00000, 3.00000) --
	(0.00000, 3.00000, 0.00000) -- cycle {};

\draw[edge] (0.00000, 0.00000, 3.00000) -- (0.00000, 3.00000, 0.00000);
\draw[edge] (0.00000, 0.00000, 3.00000) -- (3.00000, 0.00000, 0.00000);
\draw[edge] (0.00000, 3.00000, 0.00000) -- (3.00000, 0.00000, 0.00000);

\node[vertex] at (0.00000, 0.00000, 3.00000) {};
\node[vertex] at (0.00000, 3.00000, 0.00000) {};
\node[vertex] at (3.00000, 0.00000, 0.00000) {};

\node[above right] at (3.00000, 0.00000, 0.00000) {$(n/2,0,0)$};
\node[above left=1pt] at (0.00000, 3.00000, 0.00000) {$(0,n/2,0)$};
\node[above left=1pt] at (0.00000, 0.00000, 3.00000) {$(0,0,n/2)$};

\end{tikzpicture}
        \caption{Non-systematic region $\Lambda(\Gbf)=\Lambda(\Gbf')$.}\label{fig:1}
    \end{subfigure}%
    \begin{subfigure}[b]{0.5\textwidth}
        \centering
        \begin{tikzpicture}%
	[
    x={(1.000000cm, 0.000000cm)},
	y={(0.000000cm, 1.000000cm)},
	z={(-0.300000cm, -0.300000cm)},
	scale=1.000000,
	back/.style={dashed, thin},
	edge/.style={thick},
	facet/.style={fill=blue!95!black,fill opacity=0.500000},
	vertex/.style={inner sep=1pt,circle,draw=red!25!black,fill=red!75!black,thick}
    ]
%
%

\coordinate (0.00000, 0.00000, 0.00000) at (0.00000, 0.00000, 0.00000);
\coordinate (0.00000, 0.00000, 3.00000) at (0.00000, 0.00000, 3.00000);
\coordinate (0.00000, 3.00000, 0.00000) at (0.00000, 3.00000, 0.00000);
\coordinate (3.00000, 0.00000, 0.00000) at (3.00000, 0.00000, 0.00000);

\coordinate (0.00000, 0.00000, 2.50000) at (0.00000, 0.00000, 2.50000);
\coordinate (0.00000, 1.00000, 2.33333) at (0.00000, 1.00000, 2.33333);
\coordinate (0.00000, 2.33333, 1.00000) at (0.00000, 2.33333, 1.00000);
\coordinate (0.00000, 2.50000, 0.00000) at (0.00000, 2.50000, 0.00000);
\coordinate (1.00000, 1.00000, 2.20000) at (1.00000, 1.00000, 2.20000);
\coordinate (1.00000, 2.20000, 1.00000) at (1.00000, 2.20000, 1.00000);
\coordinate (2.20000, 1.00000, 1.00000) at (2.20000, 1.00000, 1.00000);
\coordinate (1.00000, 0.00000, 2.33333) at (1.00000, 0.00000, 2.33333);
\coordinate (1.00000, 2.33333, 0.00000) at (1.00000, 2.33333, 0.00000);
\coordinate (2.33333, 0.00000, 1.00000) at (2.33333, 0.00000, 1.00000);
\coordinate (2.33333, 1.00000, 0.00000) at (2.33333, 1.00000, 0.00000);
\coordinate (2.50000, 0.00000, 0.00000) at (2.50000, 0.00000, 0.00000);

\draw[->, thin] (0,0,0) -- (4,0,0) node[below] {$\lambda_1$};
\draw[->, thin] (0,0,0) -- (0,4,0) node[left] {$\lambda_2$};
\draw[->, thin] (0,0,0) -- (0,0,4) node[right] {$\lambda_3$};

\draw[edge,back] (0.00000, 0.00000, 0.00000) -- (0.00000, 0.00000, 3.00000);
\draw[edge,back] (0.00000, 0.00000, 0.00000) -- (0.00000, 3.00000, 0.00000);
\draw[edge,back] (0.00000, 0.00000, 0.00000) -- (3.00000, 0.00000, 0.00000);
\node[vertex] at (0.00000, 0.00000, 0.00000)     {};
\fill[style={fill=orange!95!black,fill opacity=0.500000}] (3.00000, 0.00000, 0.00000) -- (0.00000, 0.00000, 3.00000) -- (0.00000, 3.00000, 0.00000) -- cycle {};
\draw[edge] (0.00000, 0.00000, 3.00000) -- (0.00000, 3.00000, 0.00000);
\draw[edge] (0.00000, 0.00000, 3.00000) -- (3.00000, 0.00000, 0.00000);
\draw[edge] (0.00000, 3.00000, 0.00000) -- (3.00000, 0.00000, 0.00000);
\node[vertex] at (0.00000, 0.00000, 3.00000)     {};
\node[vertex] at (0.00000, 3.00000, 0.00000)     {};
\node[vertex] at (3.00000, 0.00000, 0.00000)     {};
\fill[facet] (2.50000, 0.00000, 0.00000) -- (2.33333, 0.00000, 1.00000) -- (2.20000, 1.00000, 1.00000) -- (2.33333, 1.00000, 0.00000) -- cycle {};
\fill[facet] (1.00000, 2.33333, 0.00000) -- (0.00000, 2.50000, 0.00000) -- (0.00000, 2.33333, 1.00000) -- (1.00000, 2.20000, 1.00000) -- cycle {};
\fill[facet] (2.33333, 1.00000, 0.00000) -- (2.20000, 1.00000, 1.00000) -- (1.00000, 2.20000, 1.00000) -- (1.00000, 2.33333, 0.00000) -- cycle {};
\fill[facet] (2.20000, 1.00000, 1.00000) -- (1.00000, 1.00000, 2.20000) -- (1.00000, 2.20000, 1.00000) -- cycle {};
\fill[facet] (1.00000, 0.00000, 2.33333) -- (0.00000, 0.00000, 2.50000) -- (0.00000, 1.00000, 2.33333) -- (1.00000, 1.00000, 2.20000) -- cycle {};
\fill[facet] (2.33333, 0.00000, 1.00000) -- (2.20000, 1.00000, 1.00000) -- (1.00000, 1.00000, 2.20000) -- (1.00000, 0.00000, 2.33333) -- cycle {};
\fill[facet] (1.00000, 2.20000, 1.00000) -- (0.00000, 2.33333, 1.00000) -- (0.00000, 1.00000, 2.33333) -- (1.00000, 1.00000, 2.20000) -- cycle {};
\draw[edge] (0.00000, 0.00000, 2.50000) -- (0.00000, 1.00000, 2.33333);
\draw[edge] (0.00000, 0.00000, 2.50000) -- (1.00000, 0.00000, 2.33333);
\draw[edge] (0.00000, 1.00000, 2.33333) -- (0.00000, 2.33333, 1.00000);
\draw[edge] (0.00000, 1.00000, 2.33333) -- (1.00000, 1.00000, 2.20000);
\draw[edge] (0.00000, 2.33333, 1.00000) -- (0.00000, 2.50000, 0.00000);
\draw[edge] (0.00000, 2.33333, 1.00000) -- (1.00000, 2.20000, 1.00000);
\draw[edge] (0.00000, 2.50000, 0.00000) -- (1.00000, 2.33333, 0.00000);
\draw[edge] (1.00000, 1.00000, 2.20000) -- (1.00000, 2.20000, 1.00000);
\draw[edge] (1.00000, 1.00000, 2.20000) -- (2.20000, 1.00000, 1.00000);
\draw[edge] (1.00000, 1.00000, 2.20000) -- (1.00000, 0.00000, 2.33333);
\draw[edge] (1.00000, 2.20000, 1.00000) -- (2.20000, 1.00000, 1.00000);
\draw[edge] (1.00000, 2.20000, 1.00000) -- (1.00000, 2.33333, 0.00000);
\draw[edge] (2.20000, 1.00000, 1.00000) -- (2.33333, 0.00000, 1.00000);
\draw[edge] (2.20000, 1.00000, 1.00000) -- (2.33333, 1.00000, 0.00000);
\draw[edge] (1.00000, 0.00000, 2.33333) -- (2.33333, 0.00000, 1.00000);
\draw[edge] (1.00000, 2.33333, 0.00000) -- (2.33333, 1.00000, 0.00000);
\draw[edge] (2.33333, 0.00000, 1.00000) -- (2.50000, 0.00000, 0.00000);
\draw[edge] (2.33333, 1.00000, 0.00000) -- (2.50000, 0.00000, 0.00000);
\node[vertex] at (0.00000, 0.00000, 2.50000)     {};
\node[vertex] at (0.00000, 1.00000, 2.33333)     {};
\node[vertex] at (0.00000, 2.33333, 1.00000)     {};
\node[vertex] at (0.00000, 2.50000, 0.00000)     {};
\node[vertex] at (1.00000, 1.00000, 2.20000)     {};
\node[vertex] at (1.00000, 2.20000, 1.00000)     {};
\node[vertex] at (2.20000, 1.00000, 1.00000)     {};
\node[vertex] at (1.00000, 0.00000, 2.33333)     {};
\node[vertex] at (1.00000, 2.33333, 0.00000)     {};
\node[vertex] at (2.33333, 0.00000, 1.00000)     {};
\node[vertex] at (2.33333, 1.00000, 0.00000)     {};
\node[vertex] at (2.50000, 0.00000, 0.00000)     {};

\end{tikzpicture}
        \caption{$\Lambda(\Sbf)$ and $\Lambda(\Gbf')$ for $q<11$.}\label{fig:2}
    \end{subfigure}
\label{fig:3}
\end{figure}

\paragraph{PIR and MLD.}
\Cref{thm:internal_basis} has the following straightforward consequence.
\begin{corollary}
    Let $\Ccal_O\leqslant\F_q^n$ be an oval code.
    Then $\Ccal_O$ is an $n/2$ PIR code.
\end{corollary}

Note moreover that the recovery sets of size two can be used in a 1S-MLD algorithm with orthogonal parity checks for the message digits, whose performance meets the bound in~\Cref {proposition:1S-MLD_upper_bound}.
Let $i\in[3]$, then each recovery set in $\Rcal_i^2(\Gbf)$ gives an equation for $m_i$, and the equations have disjoint supports.
Hence, as long as the number of errors does not exceed
\begin{equation}
    \frac{n/2-1}{2}=\frac{n-2}{4},
\end{equation}
the majority of the votes will be correct.
This matches the upper bound of~\Cref{proposition:1S-MLD_upper_bound}.
The algorithm is extremely low-cost, involving only $3n/2$ linear equations, and corrects roughly $n/4$ errors, about half the code's error-correcting capability.
By~\Cref{proposition:peterson_weldon_1SMLD}, a similar algorithm for codeword digits would correct at most $\frac{n-1}{6}$ errors, a significantly smaller fraction.

    \subsection{Extension to codes with dimension larger than 3}
To conclude the section we show with an example that good non-systematic recovery systems can also exist in dimension higher than 3.
This examples also shows that the points of the SRR with integer coordinates are not always contained in the ISRR, answering a question of~\cite[Sec. VII.B.3]{aktacs2021service}.
\begin{example}
    Consider the $[8,4,5]_7$ doubly extended Reed-Solomon code $\Ccal$ generated by
    \begin{equation}
        \Gbf=\begin{pmatrix}
            1 & 1 & 1 & 1 & 1 & 1 & 1 & 0\\
            0 & 1 & 3 & 2 & 6 & 4 & 5 & 0\\
            0 & 1 & 2 & 4 & 1 & 2 & 4 & 0\\
            0 & 1 & 6 & 1 & 6 & 1 & 6 & 1
        \end{pmatrix}.
    \end{equation}
    Since $d(\Ccal^\perp)=5$, a non-systematic object $\bbf\in\F_7^4$ can have one smallest recovery group of size 2, and many others of size 3.
    Using the generalized dual distance bound, we then have 
    \begin{equation}
        \lambda^*(\bbf,\Gbf)\leq 1+\frac{8-2}{3}=3.
    \end{equation}
    This number is again larger than the maximum achievable rate for a systematic object, which is \mbox{$1+\frac{8-1}{4}=11/4$}.
    Let $\bbf_1=(1,0,0,1)$; one can check that the minimal recovery sets of size 2 and 3 for $\bbf_1$ are
    \begin{equation}\label{equation:example_extRS_4dim}
        \Rcal(\bbf_1,\Gbf) \supseteq \{\{1, 8\}, \{3, 4, 5\}, \{2, 4, 6\}, \{2, 3, 7\}, \{5, 6, 7\}\}.
    \end{equation}
    The allocation $\lambda_{\{1,8\}}=1$, $\lambda_{\{3, 4, 5\}}=\lambda_{\{2,4,6\}}=\lambda_{\{2,3,7\}}=\lambda_{\{5,6,7\}}=1/2$ is feasible, and shows that $\lambda^*(\bbf_1,\Gbf)=3$, achieving the bound obtained above.
    It is possible to complete $\bbf_1$ to a basis where each object has the same properties. For example,
    \begin{equation}
        B=(\bbf_1,\ldots,\bbf_4)=\left((1,0,0,1),(2,6,5,0),(2,0,4,0),(2,1,5,0)\right)
    \end{equation}
    satisfies
    \begin{align}
        \Rcal(\bbf_2,\Gbf) &= \{\{2, 7\}, \{1, 3, 5\}, \{3, 4, 6\}, \{1, 4, 8\}, \{5, 6, 8\}\},\\
        \Rcal(\bbf_3,\Gbf) &= \{\{3, 6\}, \{1, 2, 5\}, \{1, 4, 7\}, \{4, 5, 8\}, \{2, 7, 8\}\},\\
        \Rcal(\bbf_4,\Gbf) &= \{\{4, 5\}, \{1, 2, 6\}, \{3, 6, 7\}, \{2, 3, 8\}, \{1, 7, 8\}\}.
    \end{align}
    This shows that a non-systematic recovery basis can again improve the recovery properties in dimensions higher than 3.
    \begin{observation}
        An open problem of~\cite[Sec. VII.B.3]{aktacs2021service} asked whether all points with integer coordinates in the SRR are points of the ISRR.
        This example shows that this is not the case.
        Consider the point $(3,0,0,0)$: a bit of computation shows that the sets listed in~\Cref{equation:example_extRS_4dim} are all the recovery sets for $\bbf_1$ of size $<4$.
        Let $\{\lambda_{i,R}\mid i\in[4],\; R\in\Rcal(\bbf_i,\Gbf)\}$ be an allocation supporting $(3,0,0,0)$; clearly $\lambda_{i,R}=0$ if $i\neq 1$. 
        Let
        \begin{align}
            a&=\lambda_{1,\{1, 8\}},\\
            b&=\sum_{|R|=3}\lambda_{1,R}=\lambda_{1,\{3, 4, 5\}}+\lambda_{1,\{2, 4, 6\}}+\lambda_{1,\{2, 3, 7\}}+\lambda_{1,\{5, 6, 7\}},\\
            c&=\sum_{|R|\geq 4}\lambda_{1,R}=3-a-b,
        \end{align}
        then from the capacity constraints we have $a\leq 1$ and $b\leq 6/3=2$.
        Applying~\Cref{lemma:total_capacity_bound} we get
        \begin{equation}
            8\geq\sum_{R\in\Rcal(\bbf_1,\Gbf)}\lambda_{1,R}\geq2a+3b+4c=12-2a-b,
        \end{equation}
        which simplifies to $2a+b\geq 0$.
        The system of inequalities
        \begin{equation}
            \begin{cases}
                2a+b\geq4\\
                a\leq1\\
                b\leq2
            \end{cases}
        \end{equation}
        has only one solution in the real numbers, which is $a=1$, $b=2$.
        Hence $c=0$, and the only nonzero values of an allocation supporting $(3,0,0,0)$ are $\lambda_{1,R}$ with $|R|=2,3$.
        The reader can check that every two sets of size 3 intersect each other: hence if, for example, $\lambda_{1,\{3,4,5\}}=1$, then $\lambda_{1,R}=0$ for every other recovery set $R$ of size 3.
        It follows there cannot be an integer allocation supporting $(3,0,0,0)$, showing that the integer points of the SRR are not contained in the ISRR in general.
    \end{observation}
\end{example}
We consider general constructions of non-systematic recovery objects with good properties for MDS codes in~\Cref{sec:max_rates_MDS}.

\section{Codes supporting $q$-ary designs}\label{sec:designs}
The interplay between codes and designs is a longstanding topic of interests for researchers in both fields.
In this section, we use the design properties of codes to study their recovery properties and the SRR.
The study of such properties of codes in connection to the SRR was initiated in~\cite{ly2025maximal}.
In~\cite{choudhary2026maximal} the authors further expanded on this subject.
We consider $q$-ary codes and the corresponding notion of $q$-ary design.

As seen in~\Cref{lem:dual_code_cosets}, the recovery properties of an object $\bbf\in\F_q^k$ with respect to a matrix $\Gbf$ are tied to the covering properties of the dual code $\Ccal^\perp$, where $\Ccal=\langle\Gbf\rangle$.
When $\Ccal^\perp$ supports a design, we find the maximum achievable rate $\lambda^*(\bbf,\Gbf)$ for all objects $\bbf$ such that $\wH_\Gbf(\bbf)$ is smaller than the design strength.
This includes both systematic objects, having $\Gbf$-weight 1, and non-systematic ones, having larger $\Gbf$-weight.
We find that $\lambda^*(\bbf,\Gbf)$ grows with $\wH_\Gbf(\bbf)$, witnessing again how \mbox{non-systematic} objects achieve better recovery performance. 
This is already sufficient to show that $\Ccal$ admits a \mbox{non-systematic} generator matrices $\Gbf$ with large $\lambda^*(\Gbf)$.
Later, we extend this property to an entire recovery basis in~\Cref{thm:SRR_designs}.
This is a general result allowing us to find balanced systems with non-systematic matrices and large $\delta(\Gbf)$.
We conclude the section with some examples.

\subsection{On codes supporting designs}
Delsarte introduced $q$-ary designs under the name of \textit{$t$-designs of type $q-1$} in~\cite{delsarte1973four}.
Let $\xbf,\ybf\in\F_q^n$; following Delsarte, we say that $\ybf=(y_1,\ldots,y_n)$ covers $\xbf=(x_1,\ldots,x_n)$ (notation: $\xbf\preceq\ybf$) if $x_i=y_i$ for every $i\in\supp(\xbf)$.
\begin{definition}\label{def:q-ary_design}
    Let $0\leq w\leq t\leq n$, then a $q$-ary $t$-$(n,w,\mu)$ design $D$ is a subset of $\F_q^n$ such that $(1)$ $\wH(\xbf)=w$ for every $\xbf\in D$ and $(2)$ every $\ybf\in\F_q^n$ of weight $t$ is covered by the same amount $\mu\geq 0$ of elements of $D$.
    The parameters $t$ and $\mu$ are the design's \textit{strength} and \textit{index}.
\end{definition}
When omitting the parameters, we say $D$ is a $q$-ary $t$-design, or simply a design.
Notice that a $0$-design is simply a collection of vectors of weight $w$.
We say a code $\Ccal$ \textit{supports} a $q$-ary design $D$ if the set of codewords of a certain weight $w$ contains $D$.
It can be checked that, when $q=2$, $\xbf\preceq\ybf$ if and only if $\supp(\xbf)\subseteq\supp(\ybf)$. Therefore, $2$-ary designs coincide with ordinary $t$-designs from design theory; we include their definition for completeness.
\begin{definition}\label{def:combi_design}
    Let $0\leq t\leq w\leq n$, and let $X$ be an $n$-set. 
    A $t$-$(n,w,\mu)$ design is a collection of $k$-subsets $D$ of $X$ such that every subset of size $t$ of $X$ is contained exactly $\mu$ elements of $D$.
\end{definition}
To emphasize the difference between designs and their $q$-ary counterpart, we will also call the former \textit{combinatorial designs}.
Many properties of combinatorial designs have a $q$-ary analog. Our reference for these properties is~\cite[Sec. 2]{assmus1976generalized}.
A $q$-ary design always yields a combinatorial design, possibly with repeated blocks.
\begin{lemma}\label{lemma:comb_designs_from_q_designs}
    (\cite[Lemma 2.2]{assmus1976generalized})
    Let $D$ be a $q$-ary $t$-$(n,w,\mu)$ design, then $\{\supp(\xbf)\mid\xbf\in D\}$ is a combinatorial $t$-$(n,w,\mu')$ design with $\mu'=\mu(q-1)^t$, possibly with repeated blocks.
\end{lemma}
There are theorems explaining how to find $q$-ary designs in codes, such as~\cite[Thm. 5.3]{delsarte1973four}, which we now recall.
While we state it for linear codes, the theorem also holds for nonlinear codes.
\begin{theorem}\label{theorem:Delsarte_qary_design}
    Let $\Ccal$ be an $[n,k,d]_q$ linear code with nonzero weights \mbox{$\omega(\Ccal)=\{i\in\{1,\ldots,n\}\mid A_i(\Ccal)\neq 0\}$} and dual distance $d^\perp$.
    Let $1\leq t\leq d^\perp$ be an integer such that
    \begin{equation}
        |\{i\in\omega(\Ccal)\mid i\geq t\}|\leq d^\perp-t.
    \end{equation}
    Then for every $j\geq t$ the set of words of weight $j$ of $\Ccal$ is a $q$-ary design.
\end{theorem}
For binary codes and combinatorial designs, the first results of this kind are due to Assmus and Mattson~\cite{assmus1967tactical}.
From a $q$-ary design, one can derive other $q$-ary designs.
\begin{proposition}\label{proposition:assmuss_derived_designs}  (\cite[Corollary 2.4]{assmus1976generalized})
    Let $D$ be a $q$-ary $t$-$(n,w,\mu)$ design, then for every coordinate position $m$ and every nonzero $\alpha\in\F_q$ the set
    \[
    D_m(\alpha)=\{\xbf\in D\mid x_m=\alpha\}
    \]
    yields a $q$-ary $(t-1)$-$(n-1,w-1,\mu)$ design.
    Moreover, the set
    \[
    D_m(0)=\{\xbf\in D\mid x_m=0\}
    \]
    yields a $(t-1)$-$(n-1,w,\mu')$ design, with $\mu'=\mu(t,t-1)$ (see \cite{assmus1976generalized} for the definition of this quantity).
\end{proposition}
These designs are called derived designs.
When $q=2$, this notion reduces to the derived designs presented in~\cite[Ch.2, Thm.13]{macwilliams1977theory}.

We now describe the maximum achievable rate for objects of certain weights using the design properties of codes.
In particular, this result shows that non-systematic objects have larger maximum achievable rates.
\begin{proposition}\label{theorem:max_rate_designs}
    Let $\Gbf$ be the generator matrix of an $[n,k,d]_q$ code $\Ccal$ with dual distance $d^\perp$, and suppose the words of weight $d^\perp$ of $\Ccal^\perp$ support a $q$-ary $t$-design. 
    Let $\bbf\in\F_q^k$ nonzero and such that \mbox{$\wH_\Gbf(\bbf)=s\leq\min\{t-1, (d^\perp-1)/2\}$}, then we have
    \begin{equation}
        \lambda^*(\bbf,\Gbf)=1+\frac{n-s}{d^\perp-s}.
    \end{equation}    
\end{proposition}
\begin{proof}
    Let $\vbf\in\F_q^n$ such that $\wH(\vbf)=s$ and $\Gbf\vbf=\bbf$, and let $D = \{\xbf\in\Ccal^\perp\mid\wH(\xbf)=d^\perp\}$ denote the $q$-ary design formed by the dual codewords.
    Using~\Cref{lem:dual_code_cosets} we find that $\Rcal(\bbf,\Gbf)$ contains one set of size~$s$ (namely, $\supp(\xbf)$) and some sets of size $s'=d^\perp-s$.
    These sets are of the form $\supp(\vbf+\cbf)$, where $\cbf\in\Ccal^\perp$ and $\vbf\preceq\cbf$.
    Since $s<t$, we can apply the $D_m(\alpha)$ construction from~\Cref{proposition:assmuss_derived_designs} $s$ times, one for each nonzero coordinate of $\vbf$, and find that the vectors $\vbf+\cbf$ are the elements of a derived $q$-ary design $D_\vbf$ on $[n]\setminus\supp(\vbf)$ with parameters $(t-s)$-$(n-s,d^\perp-s,\mu)$.
    We can then apply \Cref{lemma:comb_designs_from_q_designs}, and obtain that $D=\{\supp(\vbf+\cbf)\mid\cbf\in D,\vbf\preceq\cbf\}$ is a combinatorial $(t-s)$-$(n-s,d^\perp-s,(q-1)^{t-s}\mu)$ design on $[n]\setminus\supp(\vbf)$.
    Let $\alpha$ denote the number of blocks of $D$ covering one (and hence each) element of $[n]\setminus\supp(\vbf)$.
    Then the allocation
    \begin{equation}
        \lambda_R=\begin{cases}
            1\quad&\textnormal{if $R=\supp(\vbf)$,}\\
            \frac{1}{\alpha}\quad&\textnormal{if $R\in D$,}\\            
            0\quad&\textnormal{otherwise,}
        \end{cases}
    \end{equation}
    is trivially feasible, and shows that
    \begin{equation}
        \lambda^*(\bbf,\Gbf)\geq 1+\sum_{d\in D}\frac{1}{\alpha}=1+\frac{1}{\alpha}|D|.
    \end{equation}
    From~\cite[Eq. 5.1]{delsarte1973four} we have $|D|=\frac{n-s}{d^\perp-s}\alpha$.
    Since $s<(d^\perp-1)/2$, there can be only one recovery group of size $s$ for $\bbf$.
    The statement then follows from the fact that $s$ and $d^\perp-s$ are the two smallest sizes for recovery sets of $\bbf$.
\end{proof}
\begin{remark}
    While writing the paper, we learned of the preprint~\cite{choudhary2026maximal}, especially Theorems 2 and 3.
    Those results are stated for combinatorial designs, and~\Cref {theorem:max_rate_designs} reduces to them when $q=2$.
    The generalization to $q$-ary designs is needed here to treat nonbinary codes and to fully characterize non-systematic generator matrices.
    In particular, the authors of \cite{choudhary2026maximal} do not investigate the recovery of non-systematic objects, and their results differ from ours.
\end{remark}
Some simple algebraic manipulations show that, in the setting of the theorem above, $\lambda^*(\bbf,\Gbf)$ grows with $\wH_\Gbf(\bbf)$.
\begin{corollary}\label{corollary:max_rate_designs}
    Let $\bbf_1,\bbf_2\in\F_q^k$ such that  $1\leq\wH_\Gbf(\bbf_1)=r<\wH_\Gbf(\bbf_2)=s\leq\min\{t-1, (d^\perp-1)/2\}$.
    Then $\lambda^*(\bbf_1,\Gbf)<\lambda^*(\bbf_2,\Gbf)$.
\end{corollary}
Hence, for codes supporting designs, non-systematic objects have a higher maximum achievable rate than systematic ones.
Moreover, objects with larger $\Gbf$-weight have better recovery properties.
We now investigate whether generator matrices exist that provide good recovery for all objects.
Using~\Cref{lem:rec_basis_criterion}, we obtain the following general result.
\begin{theorem}\label{thm:SRR_designs}
    Let $\Gbf$ be the generator matrix of an $[n,k]_q$ code $\Ccal$ with dual distance $d^\perp$, and assume the words of minimum weight of $\Ccal^\perp$ support a $q$-ary $t$-design.
    Let $1\leq s\leq \min\{t-1,(d^\perp-1)/2\}$, then we have the following two cases:
    \begin{enumerate}
        \item If $q=2$, $s$ is even and $1_n\in\Ccal$, then there are at most $k-1$ linearly independent objects $\bbf\in\F_2^k$ such that $\wH_\Gbf(\bbf)=s$.
        \item In every other case, there is a recovery basis $B=(\bbf_1,\ldots,\bbf_k)$ of $\F_q^k$ such that $\wH_\Gbf(\bbf_i)=s$ for every $i=1,\ldots,k$.
        Then we have that $\Lambda(B,\Gbf)$ is balanced with $\delta(\Gbf)=1+\frac{n-s}{d^\perp-s}$.
    \end{enumerate}
\end{theorem}
\begin{proof}
    Since $s<d^\perp/2$, every $\vbf\in\F_q^n$ of Hamming weight $s$ is the coset leader of a distinct coset of $\Ccal^\perp$. 
    This means that each such $\vbf$ corresponds to a data object $\bbf\in\F_q^k$ with $\wH_\Gbf(\bbf)=s$, whose maximum achievable rate is given by~\Cref{theorem:max_rate_designs}.
    Let $V=\{\vbf\in\F_q^n\mid \wH(\vbf)=s\}$, then $B_V=\{\Gbf\vbf\mid\vbf\in V\}$ is the set of data objects of $\Gbf$-weight $s$.
    It is easily checked that $\langle V\rangle=\F_q^n$ unless $q=2$ and $s$ is even. Therefore, $\Ccal\;\cap\langle V\rangle^\perp=\Ccal\cap\{0\}=\{0\}$, and by~\Cref{lem:rec_basis_criterion} we find that $B_V$ contains a recovery basis for $\Gbf$.
    If $q=2$ and $s$ is even, $\langle V\rangle$ is the space of even-weight vectors, that is $\langle V\rangle=\langle1_n\rangle^\perp$.
    Hence $\Ccal\cap\langle V\rangle^\perp=\Ccal\cap\langle1_n\rangle$.
    If $1_n\notin\Ccal$, then there is a recovery basis $B$ contained in $B_V$, and again we find that $\Lambda(B,\Gbf)$ is balanced with the required value for $\delta(\Gbf)$.
    If $1_n\in\Ccal$, then $\dim(\Ccal\cap\langle V\rangle^\perp)=1$ and the result follows again by~\Cref{lem:rec_basis_criterion}.
\end{proof}

\begin{example}\label{ex:ternary_codes}
    Notable examples of codes supporting $q$-ary designs are known for $q=3$:
    \begin{itemize}
        \item The Golay code $\Gcal_{11}$~\cite{golay1949notes}, which is a $[11,6,5]_3$ perfect code: the codewords of weight 5 of $\Gcal_{11}$ form a ternary 3-(11, 5, 3) design~\cite{assmus1976generalized}.
        \item The dual code $\Gcal_{11}^\perp$, also known as a Generalized Hadamard (GH) code, is a $[11,5,6]_3$ code with only two nonzero weights: $A_6=132$ and $A_9=110$.
        Applying~\Cref {theorem:Delsarte_qary_design} shows that the words of weight 6 support a ternary $3$-design.
        \item The first five Pless symmetry codes~\cite{pless1972symmetry}.
        These codes are self-dual, and their minimum-weight codewords support ternary 3-designs~\cite{assmus1976generalized}.
        The parameters of the codes are $[12,6,6]_3$ (equivalent to the extended ternary Golay code), $[24,12,9]_3$, $[36,18,12]_3$, $[48,18,15]_3$, and $[60,30,18]_3$.
    \end{itemize}
    Thus, we have several ternary codes whose duals support ternary 3-designs, and~\Cref{thm:SRR_designs} applies to all of them with $s=1,2$.
    Let $\Gbf$ be a generator matrix for any of these codes.
    For $s=1$, we get a systematic recovery basis $B_1$, and for $s=2$ we get a non-systematic recovery basis $B_2$ for weight-2 objects.
    In all cases, $\Lambda(B_i,\Gbf)$ is balanced, but the maximum achievable rate is larger for $B_2$.
    For example, consider the generator matrix
    \begin{equation}\label{eq:G11_matrxc}
        \Gbf=\begin{pmatrix}
            0& 2& 2& 2& 2& 2& 1& 0& 0& 0& 0\\
            2& 0& 2& 1& 1& 2& 0& 1& 0& 0& 0\\
            2& 2& 0& 2& 1& 1& 0& 0& 1& 0& 0\\
            2& 1& 2& 0& 2& 1& 0& 0& 0& 1& 0\\
            2& 1& 1& 2& 0& 2& 0& 0& 0& 0& 1\\
        \end{pmatrix}
    \end{equation}
    of $\Gcal_{11}^\perp$. For $\bbf\in\F_3^5$ such that $\wH_\Gbf(\bbf')=s$ we have
    \begin{equation}\label{eq:max_rate_GH11}
        \lambda^*(\bbf,\Gbf)=1+\frac{11-s}{5-s}=\begin{cases}
            1+\frac{10}{4}=3,5&\text{if }s=1,\\
            1+\frac{9}{3}=4&\text{if }s=2.
        \end{cases}
    \end{equation}
    The non-systematic basis $B_2$ can be found by exhaustive search and using~\Cref{lem:rec_basis_criterion}.
    The required computations can be drastically reduced by carefully choosing a set $V\subseteq\F_3^{11}$ of vectors of weight 2 such that $\langle\vbf\mid \vbf\in V\rangle^\perp=\{0_{11}\}$.
    Let $r^{i}(\vbf)$ denote the vector obtained by cyclically shifting the coordinates of $\vbf$ by $i$ spots to the right. Then
    \begin{equation}
        V=\{r^i((1,2,0,0,0,0,0,0,0,0,0))\mid i=0,\ldots,10\}\cup\{(1,1,0,0,0,0,0,0,0,0,0)\}
    \end{equation}
    has the desired property.
    Then we find the non-systematic basis
    \begin{equation}
        B_2=(\bbf_1,\ldots,\bbf_5)=\left(\begin{pmatrix}
            1\\ 2\\ 0\\ 1\\ 1
        \end{pmatrix}\begin{pmatrix}
            0\\ 1\\ 1\\ 1\\ 2
        \end{pmatrix}\begin{pmatrix}
            0\\ 0\\ 0\\ 1\\ 2
        \end{pmatrix}\begin{pmatrix}
            0\\ 0\\ 1\\ 2\\ 0\\
        \end{pmatrix}\begin{pmatrix}
            0\\ 1\\ 2\\ 0\\ 0
        \end{pmatrix}\right),
    \end{equation}
    for which we then have $\Delta_5(4)\subseteq\Lambda(B_2,\Gbf)$.
    A conservative application of \Cref{prop:dual_dist_bound_general} (or alternatively, \cite[Cor. 5.12]{alfarano2024service}) gives the outer bound $\Lambda(B',\Hbf)\subseteq\Delta_5(21/4)$.
    It should further be noted that by computing the recovery sets we find
    \begin{align}
        \Rcal(\bbf_1,\Gbf)&\supseteq\{\{1,2\}, \{5, 6, 7\}, \{4, 9, 10\}, \{3, 8, 11\}\},\\
        \Rcal(\bbf_2,\Gbf)&\supseteq\{\{1, 11\},\{4, 5, 8\},\{3, 7, 9\},\{2, 6, 10\}\},\\
        \Rcal(\bbf_3,\Gbf)&\supseteq\{\{10, 11\},\{1, 2, 6\},\{3, 7, 8\},\{4, 5, 9\}\},\\
        \Rcal(\bbf_4,\Gbf)&\supseteq\{\{9, 10\},\{1, 2, 4\},\{5, 7, 8\},\{3, 6, 11\}\},\\
        \Rcal(\bbf_5,\Gbf)&\supseteq\{\{8, 9\},\{1, 5, 6\},\{2, 3, 10\},\{4, 7, 11\}\},
    \end{align}
    and these sets are all disjoint.
    \begin{corollary}
        The GH code $\Gcal_{11}^\perp$ is a 4-PIR code, and there is a MLD algorithm correcting one error with 20 parity checks.
    \end{corollary}
    For the Golay code $\Gcal_{11}$,~\Cref{thm:SRR_designs} shows the existence of a recovery basis $B$ for a generator matrix $\Gbf$ such that the SRR is balanced with 
    \begin{equation}
        \delta(\Lambda(B,\Gbf))=\lambda^*(\Lambda(B,\Gbf))=1+\frac{11-2}{6-2}=3.25,
    \end{equation}
    improving the maximum achievable rate found in~\cite[Example 4]{choudhary2026maximal}.
\end{example}

While~\Cref{theorem:max_rate_designs} provides sufficient conditions for the existence of certain non-systematic recovery objects with good properties, they are not necessarily optimal, as the following example shows.
\begin{example}\label{ex:ternary_Golay_extended}
    Consider the ternary extended Golay code $\Gcal_{12}$ ($\Gcal_{12}$ is also equivalent to the first Pless symmetry code), which is self-dual and has weight distribution 
    \begin{equation}
        A(\Gcal_{12})=(1,0,0,0,0,0,264,0,0,440,0,0,24).
    \end{equation}
    As in the previous example, words of weight 6 support a ternary 3-design, so~\Cref{theorem:max_rate_designs} applies to all objects of weight up to 2.
    The words of weight 6 do not support a ternary 4-design; however,
    since $d^\perp=6$, objects of weight 3 could have better recovery properties than objects of weight 2. 
    This is motivated by the fact that having $s_i=3$ and $d^\perp-s_i=3$ leaves room for better maximum achievable rates than $s_i=2$ and $d^\perp-s_i=4$ in~\Cref{prop:dual_dist_bound_general}.
    We show now how the covering properties of the Golay code imply a statement that can be used in place of~\Cref{theorem:max_rate_designs} for objects of weight 3.
    \begin{proposition}\label{prop:extended_ternary_Golay}
        Every coset of weight 3 of $\Gcal_{12}$ contains 4 codewords of weight 3 which have disjoint support.
    \end{proposition}
    \begin{proof}
        Since the number of nonzero weights of $\Gcal_{12}$ is 3, we have $d(\vbf,\Gcal_{12})\leq 3$ for every $\vbf\in\F_3^{12}$.
        The number $\alpha$ of cosets of weight 3 of $\Gcal_{12}^\perp=\Gcal_{12}$ then satisfies
        \begin{equation}
            \alpha=3^6-\left(1+\binom{12}{1}(3-1)+\binom{12}{2}(3-1)^2\right)=440,
        \end{equation}
        and only cosets of weight 3 can contain words of weight 3.
        Let $\xbf_1,\xbf_2$ be two words of weight 3 in the same coset; then we must have $\supp(\xbf_1)\cap\supp(\xbf_2)=\emptyset$, since otherwise $\xbf_1-\xbf_2\in\Gcal_{12}$ would have weight 5.
        There are exactly
        \begin{equation}
            \binom{12}{3}2^3=1760=440\cdot 4
        \end{equation}
        words of weight 3 in $\F_3^{12}$, implying (by pigeonhole) that each coset (of weight 3) contains exactly 4 words of weight 3, and they have disjoint support.
    \end{proof}
    Let $\vbf_1,\vbf_2$ be two codewords in the same coset of $\Gcal_{12}$.
    Then it is easy to show that
    \begin{equation}
        \Gcal_{12}\cap\langle\vbf_1\rangle^\perp=\Gcal_{12}\cap\langle\vbf_2\rangle^\perp.
    \end{equation}
    Since the codewords of weight 3 in $\F_3^{12}$ are partitioned in the cosets of weight 3 of $\Gcal_{12}$, if we take $V=\{\xbf\in\F_3^{12}\mid\wH(\xbf)=3\}$ then
    \begin{equation}
        B_V=\{\Gbf\vbf\mid\vbf\in V\}=\{\bbf\in\F_3^6\mid\wH_\Gbf(\bbf)=3\},
    \end{equation}
    where $\Gbf$ is any generator matrix of $\Gcal_{12}$.
    But then we can proceed as in the proof of~\Cref{thm:SRR_designs} and use~\Cref{lem:rec_basis_criterion} to find a non-systematic recovery basis $B$ of objects of weight 3.
    By~\Cref{prop:extended_ternary_Golay}, every object has 4 disjoint recovery sets of size 3, implying the following result.\begin{theorem}\label{theorem:3ary_ext_Golay}
        Let $\Gbf$ be a generator matrix for $\Gcal_{12}$, then there exists a recovery basis $B=(\bbf_1,\ldots,\bbf_6)$ of $\F_3^6$ such that for every $i$, $\Rcal(\bbf_i,\Gbf)$ contains a partition of $[12]$ in 4 disjoint sets of size 3.
        Then we have $\Lambda(B,\Gcal_{12})=\Delta_6(4)$, $\Gcal_{12}$ is a 4-PIR code and there is a 1S-MLD algorithm correcting 1 error with~24 parity checks.
    \end{theorem}
\end{example}

Since $q$-ary designs are a generalization of combinatorial designs, our results also apply to binary codes.
The following example explains interesting analogies and differences between the binary and ternary Golay codes.
\begin{example}\label{ex:binary_Golay}
    Let $\Gcal_{23}$ denote the binary $[23,12,7]_2$ Golay code, whose codewords of weight 7 are known to hold a 4-design~\cite[Ch. 20]{macwilliams1977theory}.
    The GH code $\Gcal_{23}^\perp$ has parameters $[23,11,8]_2$, and similarly to $\Gcal_{11}^\perp$ it has only few nonzero weights, namely $A_8=506$, $A_{12}=1288$ and $A_{16}=253$.
    \Cref{theorem:Delsarte_qary_design} then implies the words of weight 8 in $\Gcal_{23}^\perp$ support a 4-design.
    Let $\Gbf$ and $\Hbf$ be a generator and parity check matrix for $\Gcal_{23}$.
    Then recovery properties of $\Gbf$ then are as follows: if $\bbf\in\F_2^{12}$, then by~\Cref{theorem:max_rate_designs} we have
    \begin{equation}
        \lambda^*(\bbf,\Gbf)=\begin{cases}
            1+22/7=4,14...\quad&\textnormal{if }\wH_\Gbf(\bbf)=1,\\
            1+21/6=4,5\quad&\textnormal{if }\wH_\Gbf(\bbf)=2,\\
            1+20/5=5\quad&\textnormal{if }\wH_\Gbf(\bbf)=3,
        \end{cases}
    \end{equation}
    while for $\Hbf$ we have, for $\bbf'\in\F_2^{11}$
    \begin{equation}
        \lambda^*(\bbf',\Hbf)=\begin{cases}
            1+22/6=4,66...\quad&\textnormal{if }\wH_\Gbf(\bbf')=1,\\
            1+21/5=5,2\quad&\textnormal{if }\wH_\Gbf(\bbf')=2,\\
            1+20/4=6\quad&\textnormal{if }\wH_\Gbf(\bbf')=3;
        \end{cases}
    \end{equation}
    see~\Cref{eq:max_rate_GH11} for comparison.
    Since $s=3$ is odd,~\Cref{thm:SRR_designs} implies we can find a recovery basis of weight-3 objects for both codes, and the corresponding regions are balanced, with large maximum achievable rates.

    There is no analog for the extended binary Golay code $\Gcal_{24}$ of the results found in~\Cref{ex:ternary_Golay_extended} for the ternary counterpart.
    The reason for this is explained by~\Cref{thm:SRR_designs}: while a covering result for vectors of weight 4 in $\F_2^{24}$ analog to~\Cref{prop:extended_ternary_Golay} holds, we have that $s=4$ is even and $1_{24}\in\Gcal_{24}$.
    Hence this case falls under point 1. of~\Cref{thm:SRR_designs}, implying the maximum number of linearly independent objects of weight 4 is 11, one short of a recovery basis.
    Of course this can be fixed by adding an object of weight 3, whose maximum achievable rate is again described by~\Cref{theorem:max_rate_designs}, but the resulting system will not be balanced.
    We can also find an entire basis of objects of weight 3, again by~\Cref{thm:SRR_designs}.
\end{example}

\section{Maximum achievable rates for MDS codes}\label{sec:max_rates_MDS}
Extending the results of the previous sections to other families of codes is nontrivial, as it requires detailed control of the covering properties of dual codes.
In particular, it is interesting to focus on MDS coded systems, as MDS codes are widely used in DSS because of their strong error-correction capability.
In this section, we present results on the maximum achievable rates for non-systematic objects in MDS-coded systems.
We focus on single objects, and investigate the largest possible value of $\lambda^*(\bbf,\Gbf)$ when $\Gbf$ is a fixed generator matrix for some code $\Ccal$ and $\bbf\in\F_q^k$. 
We begin by outlining a general connection between the SRR and some existing work on list decoding.

Let $\Gbf$ be a $k\times n$ matrix, and $\Ccal=\langle\Gbf\rangle$: we have seen how cosets of $\Ccal^\perp$ containing many elements of small weight yield objects with good recovery properties with respect to $\Gbf$.
Let $\vbf\in\F_q^n$ and $\cbf\in\Ccal^\perp$, then $\xbf=\vbf+\cbf\in\vbf+\Ccal^\perp$ has weight $w$ if and only if $\dH(\vbf,\cbf)=w$.
Hence, every small-weight element in $\vbf+\Ccal^\perp$ corresponds to a codeword in $\Ccal^\perp$ close to $\vbf$.
In light of \Cref{lem:dual_code_cosets}, this establishes a correspondence between small recovery groups for $\bbf=\Gbf\vbf$ and codewords in $\Ccal^\perp$ close to $\vbf$.
In particular, to every minimal recovery set of size $r$ corresponds a word in $\Ccal^\perp$ at distance $r$ from $\vbf$.

In list decoding, one seeks a list of codewords in a code $\Ccal$ within a certain distance of some $\xbf\in\F_q^n$; moreover, one hopes that this list has small size.
\begin{definition}
    A vector $\xbf\in\F_q^n$ is $(\rho,\ell)$ list-decodable with respect to a code $\Ccal$ if the Hamming ball of radius $\rho$ centered on $\xbf$ contains $\ell$ or less elements from $\Ccal$.
\end{definition}
A vector $\vbf$ with this property is, heuristically, a bad input for a list decoder for $\Ccal^\perp$, because for a small radius the list size is already quite large.
Such worst-case codeword configurations are studied in the context of list decoding, to understand its limitations~\cite{guruswami2002combinatorial,justesen2001bounds}.
Results from this line of work translate nicely to the problem of finding objects with large maximum achievable rate for certain codes, as the following example shows.

\begin{example}\label{example:justesen}(Example 1, Sec. II \cite{justesen2001bounds})
    Let $3|n=q-1$ and $\alpha$ be a primitive element of $\F_q$. The polynomial
    \begin{equation*}
        g(x)=\prod_{i=1}^{2n/3-1}(x-\alpha^i)
    \end{equation*}
    generates (as a generator polynomial for a cyclic code) a Reed-Solomon code $\Ccal^\perp \leqslant \F_q^n$ of rate $1/3+1/n$; the minimum distance is $d^\perp=2n/3$.
    Let $b=n/3$ and consider the polynomials
    \begin{equation}
        c_1(x)=\frac{(x^n-1)(x-\alpha^{n/3})}{(x-1)(x-\alpha^{n/3})(x-\alpha^{2n/3})}=(x-\alpha^b)\left(\sum_{i=0}^{b-1}x^{3i}\right)\quad\textnormal{and}\quad c_2(x)=-\alpha^{2b}xc_1(x).
    \end{equation}
    Since $(-\alpha^{2b}x)(-\alpha^b)=x$, the codewords corresponding to these two polynomials are
    \begin{align}
        \cbf_1&=(-\alpha^b,1,0,-\alpha^b,1,0,\ldots,-\alpha^b,1,0),\\
        \cbf_2&=(0,1,-\alpha^{2b},0,1,-\alpha^{2b},\ldots,0,1,-\alpha^{2b}).
    \end{align}
    Hence taking $\vbf=(0,1,0,0,1,0,\ldots,0,1,0)$, we find that $\vbf$ is $(n/3,3)$-list decodable, and the coset $\vbf+\Ccal^\perp$ contains three elements of weight $d^\perp/2=n/3$ and having disjoint support (namely, $\vbf$, $\vbf-\cbf_1$ and $\vbf-\cbf_2$).
    Let $\Gbf$ be a generator matrix for $\Ccal=(\Ccal^\perp)^\perp$, which is a $[n,k=2n/3-1,d]_q$ MDS code, and let $\Gbf\vbf=\bbf\in\F_q^k$; then
    \begin{equation}
        \Rcal(\bbf,\Gbf)\supseteq\{R_1=\supp(\vbf),R_2=\supp(\vbf-\cbf_1),R_3=\supp(\vbf-\cbf_2)\},
    \end{equation}
    showing that $\lambda^*(\bbf,\Gbf)=3$.
    For comparison, the maximum achievable rate of a systematic object is bounded by
    \begin{equation*}
        \lambda_i^{\max}=1+\frac{n-1}{(2n/3)-1}=\frac{5}{2}+O\left(n^{-1}\right).
    \end{equation*}
\end{example}

In general, non-systematic objects with good recovery properties give worst-case list decoding configurations, but the converse is not always true.
This is because list decoding only cares about distances (between a received word and the closest codewords), whereas studying an object's recovery properties requires controlling the supports of the codewords in the relative coset of the dual code.
In \Cref{example:justesen}, the fact that $\vbf$, $\vbf-\cbf_1$, and $\vbf-\cbf_2$ have disjoint support is key to achieving a higher rate.

In the following, we focus on a specific class of MDS codes.
\begin{definition}
    Let $q$ be a prime power, $S\subseteq\F_q$ with $|S|=s$ and fix an ordering $\bar S=(p_1,\ldots,p_s)$ of the elements of $S$.
    For $0< k\leq q$, let $\F_q[x]_{<k}$ denote the set of univariate polynomials of degree strictly smaller than $k$.
    Let $\vbf=(v_1,\ldots,v_s)\in(\F_q^*)^s$. 
    The Generalized Reed Solomon (GRS) code of dimension $k$, evaluation points $\bar S$ and prefactors $\vbf$ is the code
    \begin{equation}
        \textnormal{GRS}(k,\bar S,\vbf)=\{(v_1f(p_1),\ldots,v_sf(p_s))\mid f\in\F_q[x]_{<k}\}.
    \end{equation}
\end{definition}
GRS codes are archetypal MDS codes~\cite[Ch. 10]{macwilliams1977theory}.
In particular, the dual of a GRS code is again a GRS code.
The two most studied cases in the literature are $S=\F_q^*$ and $S=\F_q$, both with prefactors $1_{|S|}$.
They are called Reed-Solomon (RS) and extended Reed-Solomon (ERS) codes, respectively.

We now present a general construction of bad list-decoding configurations using good polynomials.
\begin{definition}
    Let $r\geq0$; an $r$-good polynomial is a polynomial $p(x)\in\F_q[x]$ such that
    \begin{enumerate}
        \item $deg(p)=r+1$,
        \item there is a subset $S\subseteq\F_q$ of size $n$ that has a partition into sets of size $r+1$ $S_1,\ldots,S_{n/(r+1)}$ such that $p$ is constant on each $S_i$.
    \end{enumerate}
\end{definition}
Good polynomials are especially important for constructing optimal Locally Recoverable Codes~\cite{tamo2014family}.
We now show how to use them to construct bad list-decoding configurations for GRS codes.
Since we are interested in bad list decoding configurations for dual codes, we state the result using the notation of duals.

\begin{proposition}\label{prop:list_dec_good_pols}
    Let $p(x)$ be an $r$-good polynomial on a subset $S\subseteq\F_q$ of size $|S|=n=(r+1)\ell$, with partition $S=S_1\sqcup \ldots\sqcup S_\ell$.
    Let $k^\perp=n-2r-1$ and $\Ccal^\perp=\textnormal{GRS}(k,\bar S,1_n)$, then there exists $\vbf\in\F_q^n$ such that
    \begin{itemize}
        \item $\min\{\wH(\xbf)\mid\xbf\in\vbf+\Ccal^\perp\}=r+1$;
        \item if we let $W_{r+1}(\vbf+\Ccal^\perp)=\{\xbf\in\vbf+\Ccal^\perp\mid\wH(\xbf)=r+1\}$, then $|W_{r+1}(\vbf+\Ccal^\perp)|=\ell$ and for every two $\xbf,\ybf\in W_{r+1}(\vbf+\Ccal^\perp)$ we have $\supp(\xbf)\cap\supp(\ybf)=\emptyset$.
    \end{itemize}
\end{proposition}
\begin{proof}
    To fix an ordering on $S$ we order each set $S_i$ as $\bar S_i=(s_{i,1},\ldots,s_{i,r+1})$ and consequently we let
    \begin{equation}
        \bar S=(s_{1,1},\ldots,s_{1,r+1},s_{2,1},\ldots,s_{2,r+1},s_{3,1}\ldots,s_{\ell,r+1}).
    \end{equation}
    Let $\alpha_i=p(s_{i,a})$ (where $a$ can be any value among $1,\ldots,r+1$): Since $\deg(p(x))\geq 1$ we have $\alpha_i\neq\alpha_j$ for every $i\neq j$.
    The polynomials
    \begin{equation}
        p_i(x)=p(x)-\alpha_i,\quad i=1,\ldots,\ell,
    \end{equation}
    are also good polynomials with respect to the same partition, and $p_i(x)=0$ on $S_i$.
    Consider the polynomials
    \begin{equation}
        r_i(x)=\prod_{j\neq i}p_j(x),\quad i=1,\ldots,\ell,
    \end{equation}
    then we have
    \begin{equation}
        r_i(s)=\begin{cases}
            0&\quad\text{if $s\notin S_i$},\\
            \prod_{j\neq i}(\alpha_i-\alpha_j)\neq0&\quad\text{if $s\in S_i$.}
        \end{cases}
    \end{equation}
    Now consider the set of polynomials $\{r_{1b}(x)=r_1(x)-r_b(x)\mid b\in\{2,\ldots,\ell\}\}$; we have that 
    \begin{equation}
        r_{1b}(s)=\begin{cases}
            0&\quad\textnormal{if }s\in S_i, i\neq 1,b,\\
            -r_b(s)&\quad\textnormal{if }s\in S_b,\\
            r_1(s)=\prod_{j\neq 1}(\alpha_1-\alpha_j)&\quad\textnormal{if }s\in S_1.
        \end{cases}    
    \end{equation}
    Notice in particular that the value of $r_{1b}(x)$ on $S_1$ is a constant independent of $b$.
    As a consequence, the evaluation vectors $\vbf_{1b}=(r_{1b}(s)\mid s\in \bar S)$ have the following properties:
    \begin{itemize}
        \item they all coincide on the coordinates corresponding to $S_1$, meaning the first $r+1$ coordinates.
        \item for every $b\neq 1$ there is exactly one vector in the collection (corresponding to the evaluation of $r_{1b}(x)$) such that the coordinates corresponding to $S_b$ are nonzero.
    \end{itemize}
    Since $\deg(r_{1b}(x))=n-2m$, we have $\vbf_{1b}\in\Ccal^\perp$ for every $b=2,\ldots,\ell$.
    The theorem is then proved by taking $\vbf=\vbf_1=(r_1(s)\mid s\in\bar S)$.
\end{proof}
The code $\Ccal^\perp$ has minimum distance $2r+2$, and $\vbf$ is $(r+1,\ell)$ list decodable but not $(r+1,\ell-1)$ list decodable.
Let $S\subseteq\F_q$, $|S|=n$ and $\Ccal^\perp$ be the $[n,n-2r+1]_q$ GRS code of the Theorem above. 
The following Corollary spells out the recovery properties of the object related to the coset $\vbf+\Ccal^\perp$.
\begin{corollary}\label{cor:MDS_max_rate}
    Under the assumptions of the Theorem above, let $\Gbf$ be a generator matrix for $\Ccal=(\Ccal^\perp)^\perp$ and $\bbf=\Gbf\vbf$; then
    \begin{equation}
        \lambda^*(\bbf,\Gbf)=\frac{n}{r+1}=\ell.
    \end{equation}
\end{corollary}
\begin{proof}
    By point 2. of~\Cref{prop:list_dec_good_pols}, $\bbf$ has $\ell$ disjoint recovery groups of size $r+1$.
    Notice that there cannot be recovery groups of size smaller than $r+1$ for $\bbf$, by~\Cref{lem:dual_code_cosets}, hence by~\Cref{prop:dual_dist_bound_general} we have $\lambda^*(\bbf,\Gbf)=n/(r+1)=\ell$.
    Assigning to each of the groups of size $r+1$ a requested rate of 1 gives an allocation showing the result.
\end{proof}
Notice that $\Ccal$ has dimension $k=2r-1$, hence the quatity above rewrites as 
\begin{equation}
    \lambda^*(\bbf,\Gbf)=\frac{2n}{k+1}.
\end{equation}
Let $\sbf\in\F_q^k$ be a systematic object with respect to $\Gbf$, meaning, for example, that $\sbf$ is one of the columns of $\Gbf$.
By~\cite[Sec. III.B]{ly2026serviceMDS} we have
\begin{equation}
    \lambda^*(\sbf,\Gbf)=1+\frac{n-1}{k}<\lambda^*(\bbf,\Gbf),
\end{equation}
again showing that well-constructed non-systematic objects have better recovery properties of systematic ones.
We conclude this section with a couple of concrete examples.
\begin{example}\label{ex:RS_codes}
    Let $m\in\N$, $t=\min\{s\in\N\mid m\textnormal{ divides }q^s-1\}$ and $S=\F_{q^t}^*$.
    Then $x^m-1$ is an $(m-1)$-good polynomial with the partition of $S$ given by the cyclotomic cosets.
    Let $n=q^t-1=|S|$, $k^\perp=n-2m+1$ and $\bar S$ be any ordering of the elements of $S$.
    By~\Cref{prop:list_dec_good_pols} we find that the code $\Ccal^\perp=\textnormal{GRS}(k^\perp,\bar S,1_n)$ has a coset $\vbf+\Ccal^\perp$, $\vbf\in\F_q^n$, such that the supports of the words of weight $m$ in $\vbf+\Ccal$ form a partition of the set $\{1,\ldots,n\}$ of coordinates.
    Let $k=2m-1$, and let $\Gbf$ be a generator matrix for the $k$-dimensional code $\Ccal=(\Ccal^\perp)^\perp$.
    Consider $\bbf=\Gbf\vbf\in\F_q^{2m-1}$, then \begin{equation}
        \Rcal(\bbf,\Gbf)\supseteq\{\supp(\xbf)\mid\xbf\in\vbf+\Ccal\}\supseteq\{\supp(\xbf)\mid\xbf\in\vbf+\Ccal, \, \wH(\xbf)=m\},
    \end{equation}
    and by~\Cref{cor:MDS_max_rate} we have $\lambda^*(\bbf,\Gbf)=\frac{n}{m}=\frac{2n}{k+1}$.
\end{example}
The construction of~\Cref{ex:RS_codes} also applies to ERS codes by suitably extending the vectors with zero coordinates.
In the case of ERS codes, the family of linearized polynomials gives another example of good polynomials for the construction of~\Cref{prop:list_dec_good_pols}.
\begin{example}
    Let $p$ be a prime, $q=p^t$ and $0\leq s\leq t$, then a linearized polynomial is a polynomial $f(x)\in\F_q[x]$ of the form
    \[
    f(x)=\sum_{i=1}^sa_ix^{p^i}
    \]
    where $a_0,a_s\neq0$.
    $s$ is the $q$-degree of $f(x)$.
    Linearized polynomials are good polynomials over $S=\F_q$, because the set of zeros of a linearized polynomial is an $ \F_p$-linear subspace of $\F_q=\F_p^t$.
    In particular, if $f(x)$ is a linearized polynomial of $q$-degree $s$, then it is a $p^s-1$ good polynomial over $S=\F_q$, with the partition given by an $\F_p$-subspace and its cosets.
    Let $n=q$, $\Ccal^\perp=\textnormal{GRS}(k^\perp,\bar S,1_n)$, where $k^\perp=p^t-2p^s+1$ and $\bar S$ is any ordering of $S$.
    Then applying~\Cref{prop:list_dec_good_pols} we find $\vbf\in\F_q^q$ such that $\vbf+\Ccal^\perp$ contains $p^{t-s}$ elements of Hamming weights $p^s$ and having disjoint support.
    Let $\Gbf$ be a generator matrix for $\Ccal=(\Ccal^\perp)^\perp$ and $\bbf=\Gbf\vbf$.
    By~\Cref{cor:MDS_max_rate} we have that $\lambda^*(\bbf,\Gbf)=\frac{n}{p^s}=p^{t-s}$.
\end{example}
These results show that it is possible to increase the maximum achievable rate for an object in an MDS coded system using non-systematic objects.
Extending these results to find entire recovery bases is an interesting research direction for future work.

\medskip

\paragraph{Acknowledgment :} The authors thank Matteo Bertuzzo's contribution to improving the statement of~\Cref{lem:dual_code_cosets}.

\medskip

\bibliographystyle{plain}
\bibliography{refs}

\end{document}